\documentclass[11pt,a4paper]{article}

\usepackage[utf8]{inputenc}
\usepackage[T1]{fontenc}
\usepackage{color}
\usepackage{amssymb}
\usepackage{amsmath,amsfonts,amsthm}
\usepackage{graphicx}
\usepackage{mathtools}
\usepackage{bm}
\usepackage{bbm}
\usepackage[english]{babel}
\usepackage{hyperref}
\hypersetup{citecolor=red,colorlinks=true,filecolor=red,linkcolor=blue,linktocpage=true,urlcolor=blue}
\usepackage[titletoc,toc,title]{appendix}
\numberwithin{equation}{section}
\usepackage{cleveref}
\usepackage[margin=2.5cm]{geometry}
\usepackage{cite}
\usepackage{float}
\usepackage{enumitem}
\usepackage{booktabs}
\usepackage[font={footnotesize,it}]{caption}

\theoremstyle{remark}

\newcommand{\cL}{\mathcal{L}}
\newcommand{\bcL}{\bar{\mathcal{L}}}
\newcommand{\no}[1]{{:}\,#1\,{:}}
\newcommand{\bms}{\mathfrak{bms}_3}
\newcommand{\BMS}{\mathrm{BMS}_3}
\newcommand{\Vir}{\mathrm{Vir}}
\newcommand{\dd}{\mathrm{d}}
\newcommand{\eps}{\epsilon}
\newcommand{\Dpol}{\mathscr{D}}
\usepackage{mathrsfs}

\long\def\symbolfootnote[#1]#2{\begingroup%
\def\thefootnote{\fnsymbol{footnote}}\footnote[#1]{#2}\endgroup}

\newcommand{\khu}{{\it Department of Physics, College of Science, Kyung Hee University, 26, Kyunghee-daero, Dongdaemun-gu, Seoul 02447, Republic of Korea}} 

\newcommand{\ncts}{{\it Physics Division, National Center for Theoretical Sciences, National Taiwan University, Taipei 106319, Taiwan}}

\begin{document}
\begin{center}
~\vspace{20pt}

\thispagestyle{empty}
{\Large \bf Quantum KdV charges in Carrollian conformal field theory}
\vspace{30pt}

Yoshiki Fukusumi${}^{1}$\symbolfootnote[1]
{Email:~\tt y1224.fukusumi@gmail.com},
Himanshu Parihar${}^{2}$\symbolfootnote[2]
{Email:~\tt himansp@khu.ac.kr}

\vspace{0.4cm}

\vspace{5pt}${{}^{1}}$\ncts

\vspace{5pt}${{}^{2}}$\khu

\vspace{1cm}

\begin{abstract}
We construct the quantum Korteweg-de Vries (KdV) charges of two-dimensional Carrollian conformal field theory whose symmetry algebra is the centrally extended $\BMS$ algebra with superrotation current $T$ and supertranslation current $M$. Contracting the Virasoro KdV charges on the vacuum that the ultra-relativistic limit selects, we obtain a closed form expression for all spins. The resulting charges form a supertranslation tower $I^M_{2n-1}$ that is given by the classical part of the Virasoro charge transcribed to $M$, and a mixed tower $I^L_{2n-1}$, linear in $T$ which inherits genuine quantum corrections. An intrinsic construction on the $\BMS$ cylinder reproduces this through spin six and shows that the corrections are required for commutativity. On highest-weight modules the charges are non-diagonalisable, their generalised eigenvalues are polynomial in $(h_L,h_M,c_L,c_M)$ and depend on a descendant only through its oscillator content, and resum the KdV-deformed characters into closed infinite products. The construction extends to the Carrollian $W_N$-algebras built from free fields. For $N=3$ we obtain the charges of spins $2$, $3$, $5$ and $6$ from the quantum Boussinesq hierarchy and find a one-loop term that no local lower charge can absorb, together with algebraic generalised eigenvalues whose characters nevertheless remain in closed form.
\end{abstract}

\end{center}

\newpage
\setcounter{footnote}{0}
\tableofcontents
\newpage

\section{Introduction}
\label{sec:intro}

A two-dimensional conformal field theory (CFT) contains, inside (a completion of) the
universal enveloping algebra of the Virasoro algebra, an infinite commutative subalgebra
generated by the quantum Korteweg-de Vries (KdV) charges
\cite{Sasaki:1987mm,Eguchi:1989hs,Bazhanov:1994ft}
\begin{equation}
  I_{2n-1}=\int_{0}^{2\pi}\frac{d u}{2\pi}\,T_{2n}(u),
  \qquad
  \big[I_{2n-1},I_{2m-1}\big]=0,
  \label{eq:cftKdV}
\end{equation}
where $T_{2n}$ is a normal-ordered differential polynomial of degree $n$ in the stress
tensor. The first members are $T_2=T$, $T_4=\no{T^2}$ and
$T_6=\no{T^3}+\frac{c+2}{12}\no{(T')^2}$. Their classical origin is Magri's
observation that the second Hamiltonian structure of the KdV equation is the Virasoro
algebra \cite{Magri:1977gn}, so that the classical charges are the Hamiltonians of the
KdV hierarchy. Their quantum versions exist as elements of the enveloping algebra
\cite{Sasaki:1987mm,Eguchi:1989hs,Bazhanov:1994ft} with the lower-degree terms such
as the $\frac{c+2}{12}$ in $T_6$, fixed by commutativity. 
More intuitively, the quantum KdV charge can be interpreted as integral of motions determined by the Virasoro generators which characterize the conformal or dynamical properties of the models. Hence, the systematic studies on the quantum KdV charges and the deformation of CFTs by them are fundamental in studying the dynamical properties of the models\cite{Dijkgraaf:1996iy}. One can see vast connections between the dynamical properties of series of chiral fluids and the chiral deformations by the quantum KdV charges in \cite{Dijkgraaf:1996iy} (the $W_{1+\infty}$ symmetry in the fractional quantum Hall fluid\cite{Cappelli:1992yv,Cappelli:1994wb}, for example).

More technically, the quantum KdV charges play an important role in establishing the integrable structure of
two-dimensional conformal field theory. They survive the $\Phi_{1,3}$ perturbation
and thereby control the massive integrable deformations and massless flows of minimal models
\cite{Zamolodchikov:1987ti,Zamolodchikov:1989hfa}. Their joint spectrum is encoded in the
Baxter $Q$-operators and the thermodynamic Bethe ansatz of Bazhanov, Lukyanov and
Zamolodchikov and, through the ODE/IM correspondence, in the spectral determinants of
Schr\"odinger operators \cite{Bazhanov:1996dr,Bazhanov:1998wj,Dorey:1998pt}. More
recently the charges have been studied from the point of view of thermalisation and
holography. Since every CFT$_2$ carries infinitely many of them, the eigenstate
thermalisation hypothesis must be replaced by its generalised form, in which the
relevant equilibrium state is a generalised Gibbs ensemble with chemical potentials
for the KdV charges \cite{deBoer:2016bov,Lashkari:2016vgj,Dymarsky:2019etq}. The
corresponding partition functions and thermal correlators have been computed at large
central charge \cite{Dymarsky:2018lhf,Maloney:2018yrz,Maloney:2018hdg,Brehm:2019fyy},
in a series of CFTs together with their (quasi-) modular properties
\cite{Downing:2021mfw,Downing:2024nfb,Ashok:2026cyi}, and in the semiclassical limit of the spectrum
\cite{Dymarsky:2022dhi}. On the gravitational side the charges correspond to
KdV-type boundary conditions for three-dimensional gravity and to black holes carrying
KdV charges
\cite{Perez:2016vqo,Ojeda:2019xih,Grumiller:2019tyl,Dymarsky:2020tjh}, and the fate
of the charges under the $T\bar T$ deformation has been determined
\cite{LeFloch:2019wlf}. The hierarchy generalises to $W_N$-algebras\cite{Fateev:1987vh,Fateev:1987zh,Bouwknegt:1992wg}, where the
quantum Boussinesq charges of $W_3$ are known in closed form through spin six and
beyond \cite{Bazhanov:2001xm,Ashok:2024ygp}. Consequently, the CFT provides the useful information of gravity.

On the other hand, when focusing on the recent development on the studies on gravity, two-dimensional Carrollian conformal field theories (CCFT$_2$) are the natural
counterparts of these theories on null manifolds. The Carroll symmetry arises from the
Poincar\'e group in the limit of vanishing speed of light \cite{Levy-Leblond:1965dsc},
and its conformal extension in two dimensions is the infinite-dimensional $\BMS$
algebra \cite{Duval:2014uva} whose centrally extended form \cite{Barnich:2006av}
contains a Virasoro subalgebra of superrotations with central charge $c_L$ and an
abelian ideal of supertranslations with central charge $c_M$. The same algebra is the
asymptotic symmetry algebra of asymptotically flat three-dimensional gravity which
makes CCFT$_2$ the candidate dual in flat-space holography
\cite{Bagchi:2010zz,Bagchi:2012xr,Barnich:2012rz}. It is the residual worldsheet
symmetry of tensionless strings \cite{Isberg:1993av,Bagchi:2015nca} and through the
exchange of space and time peculiar to two dimensions, it coincides with the Galilean
conformal algebra \cite{Bagchi:2009my}. 
A CCFT$_2$ can be obtained from a relativistic
CFT$_2$ by an ultra-relativistic In\"on\"u-Wigner contraction of $\Vir\oplus\Vir$, however it is different from a conformal field theory: its highest-weight representations \cite{Bagchi:2009pe,Campoleoni:2016vsh}
are non-unitary and the supertranslation zero mode is not diagonalisable on them, its stress tensor is linear in the null
time, and the vacuum selected by the contraction is not the vacuum of the parent CFT
\cite{Bagchi:2016bcd,Bagchi:2019unf,Bagchi:2020fpr}. 
Moreover, the Weyl anomaly in BMS field theories has been investigated in \cite{Bagchi:2021gai} and the bulk reconstruction of scalar excitations in the flat limit of the AdS$_3$/CFT$_2$ has been explored in \cite{Hao:2025btl}. In other words, one can interpret the CCFT as a new class of CFTs constructed from the phenomenology of the gravity. See \cite{Bagchi:2025vri} for a review and further developments in CCFT. 

Keeping in mind these two research directions on the quantum KdV charges and CCFTs, it is natural to ask whether CCFT$_2$ inherits an integrable structure and in what form. At the classical level, it is known that the $\mathfrak{bms}_3$ Poisson
structure admits an infinite family of commuting Hamiltonians built from generalised
Gelfand-Dikii polynomials, organised in two towers and these govern the boundary
dynamics of locally flat spacetimes \cite{Fuentealba:2017omf}. The existence of
commuting KdV-like charges in the enveloping algebra of $\bms$ was also noted at the
classical level in \cite{Rodriguez:2021tcz}. The quantum version has, to our
knowledge, not been constructed, and it does not follow from the classical one by
simply promoting the classical Hamiltonians to normal-ordered operators, nor from
the Virasoro charges by simply taking the limit of their classical parts. The quantum
Virasoro charges should contain normal-ordering corrections of lower degree in the stress
tensor than the classical terms. The classical terms are formally subleading in the contraction
parameter, but the exact form of Carrollian charges from the corrections is decided by the normal ordering of the contracted theory i.e. by the
vacuum on which the contraction is performed. Determining this requires an
operator-level analysis. The quantum charges are
also what is needed for the applications listed above in the Carrollian setting: a
generalised Gibbs ensemble for flat-space holography, the Carrollian analogues of the
thermodynamic Bethe ansatz and of the ODE/IM correspondence, and a characterisation of
KdV-charged flat-space cosmologies. The theory deformed by the Carrollian analogue of quantum KdV charges can also be regarded as a natural continuation of the research direction in \cite{Dijkgraaf:1996iy}. Hence, we expect that our discussion will be useful for further understanding of the dynamical properties of CCFTs as in the usual CFTs. In this paper we construct the quantum KdV
charges of CCFT$_2$, both by contraction and intrinsically, determine their spectrum
and extend the construction to the Carrollian $W_N$-algebras. The main results are the following.

\begin{itemize}[leftmargin=*]
\item \emph{Two towers from the Carrollian contraction} (\cref{sec:contraction}):
Contracting $\Vir\oplus\Vir$ ultra-relativistically, with the antiholomorphic sector
quantised on the state that the contraction identifies with the Carrollian vacuum and
writing the
Virasoro charge as a sum of homogeneous pieces $I_{2n-1}=\sum_{d\le n}I^{(d)}_{2n-1}$ in
which the Virasoro modes $\cL_k$ and $c$ carry degree one, the Carrollian charges are given by
\begin{equation}
  I^{M}_{2n-1}=2^{1-n}\,I^{(n)}_{2n-1}\Big|_{\cL_k\to M_k,\;c\to c_M},
  \qquad
  I^{L}_{2n-1}\simeq2^{1-n}\Big(\Dpol I^{(n)}_{2n-1}+2\,I^{(n-1)}_{2n-1}\Big)\Big|_{\cL_k\to M_k,\;c\to c_M},
  \label{eq:intro-main}
\end{equation}
with $\Dpol$ the polarisation that replaces one $M_k$ by $L_k$ (or $c_M$ by $c_L$), and
$\simeq$ denoting equality up to an admixture of lower charges of the
supertranslation tower.
The supertranslation tower is the ``classical part'' of the Virasoro charge transcribed
to $M$ and the mixed tower is its first polarisation plus the first subleading piece.
Commutativity of all charges follows from the Virasoro case in one line.

\item \emph{Intrinsic construction and quantum corrections} (\cref{sec:intrinsic}): The
charges are reproduced as integrals of local densities on the $\BMS$ cylinder which is selected
by conservation in Carrollian time. Through spin six the supertranslation tower is given
by its classical density but the mixed tower is not: the mode-ordered density with
classical coefficients fails to commute with $I^L_3$, and the quantum correction that
restores commutativity is the Carrollian image of the $(c+11)/6$ and
$\tfrac32\sum \cL_{1-2r}\cL_{2r-1}$ terms of the Virasoro charge $I_5$.

\item \emph{Spectrum} (\cref{sec:spectrum}): On a primary $|h_L,h_M\rangle$ the
eigenvalues factorise,
$\lambda_{M,2n-1}=2^{1-n}\lambda_{M,1}^{\,n}$ and
$\lambda_{L,2n-1}=n\,2^{1-n}\lambda_{L,1}\lambda_{M,1}^{\,n-1}$ with
$\lambda_{L,1}=h_L-\tfrac{c_L}{24}$, $\lambda_{M,1}=h_M-\tfrac{c_M}{24}$, up to
admixtures of lower charges. On descendants the charges are non-diagonalisable as
$M_0$ itself is. Their generalised eigenvalues depend on a descendant only through its
oscillator content $\{n_i\}$ and are given by sums of single-oscillator contributions
e.g. $\sum_i\omega_{n_i}$ with $\omega_n=2nh_M+\tfrac{c_M}{12}n(n^2-1)$ for $I^L_3$.
As a consequence the KdV-deformed character resums,
\begin{equation}
  \mathrm{Tr}\,q^{I^L_1}e^{-\mu I^L_3}
  = q^{\lambda_{L,1}}e^{-\mu\lambda_{L,3}}\prod_{n\ge1}
  \Big(1-q^{n}e^{-\mu(n\lambda_{M,1}+\omega_n)}\Big)^{-2},
\end{equation}
something that has no closed-form analogue in the Virasoro case.

\item \emph{Classical limit} (\cref{sec:classical}): The $\hbar\to0$ limit reproduces the
flows and the first dispersive Hamiltonians of the bi-Hamiltonian $\BMS$ hierarchy of
\cite{Fuentealba:2017omf} and identifies the Carrollian quantum hierarchy as the one
selected by contraction of the Bazhanov-Lukyanov-Zamolodchikov (BLZ) family \cite{Bazhanov:1994ft}.

\item \emph{Carrollian $W_N$-algebras} (\cref{sec:WN}): The argument uses only the
existence of a commuting family in each chiral half and a contraction that preserves
normal ordering, so it applies to the Carrollian $W_N$-algebras constructed from free
fields in \cite{Fredenhagen:2025aqd}, whose ``flipped'' construction is precisely the
Carrollian contraction on the Carrollian vacuum. For $N=3$ the parent charges are those
of the quantum Boussinesq hierarchy \cite{Bazhanov:2001xm} and we obtain the eight
Carrollian charges of spins $2,3,5,6$ explicitly, together with their spectrum and
deformed characters. Two new features appear: the spin-six mixed charge contains a
term $-\frac12\int M^2$ that no local lower charge can remove, and the spin-two and
spin-three oscillators of each mode mix, so the generalised eigenvalues carry square
roots $\pm s_n$ while the characters remain closed-form products over
$\cosh(B_ns_n)$.
\end{itemize}

The paper is organized as follows. \Cref{sec:conventions} fixes conventions: the
algebra, the cylinder currents, the normal ordering, the highest-weight modules, the
conservation condition that selects charges and the Carrollian contraction. In
\cref{sec:contraction} we compute the KdV charges in CCFT$_2$ for
$n\le3$. In \cref{sec:intrinsic} we obtain the same charges intrinsically. Subsequently in
\cref{sec:spectrum} we study the spectrum on primaries and descendants, and derive the
deformed characters. \Cref{sec:classical} treats the classical limit and
\cref{sec:WN} extends the construction to the Carrollian $W_3$-algebra.
Finally we conclude with a summary and disscussion in
\cref{sec:discussion}. The Virasoro formulae we rely on are
collected in appendix \ref{app:BLZ}.

\section{Conventions}
\label{sec:conventions}

\subsection{The algebra and the currents on the cylinder}

We consider a two-dimensional Carrollian conformal field theory on the null cylinder
$\mathbb{R}\times S^1$ with coordinates $(u,\phi)$, $\phi\sim\phi+2\pi$. We primarily follow the standard notations in the fields and we only note a review again \cite{Bagchi:2025vri} and general references on CFTs \cite{Ginsparg:1988ui,DiFrancesco:1997nk,Recknagel:2013uja} to make the discussions focused. In particular, we assume the radial quantisation and the normal ordering in \cite{Bagchi:2025vri}. The symmetry
algebra is the centrally extended $\BMS$ algebra which is generated by superrotations $L_n$ and
supertranslations $M_n$ as
\begin{equation}
\begin{aligned}
[L_n,L_m]&=(n-m)L_{n+m}+\frac{c_L}{12}\,n(n^2-1)\,\delta_{n+m,0},\\
[L_n,M_m]&=(n-m)M_{n+m}+\frac{c_M}{12}\,n(n^2-1)\,\delta_{n+m,0},\\
[M_n,M_m]&=0 .
\end{aligned}
\label{eq:bms}
\end{equation}
where $n,m$ are the integers characterzing the modes expansion.
On the slice $u=0$ the superrotation current $T(\phi)$ and the supertranslation current
$M(\phi)$ are
\begin{equation}
T(\phi)=\sum_{n\in\mathbb{Z}}L_n\,e^{-in\phi}-\frac{c_L}{24},
\qquad
M(\phi)=\sum_{n\in\mathbb{Z}}M_n\,e^{-in\phi}-\frac{c_M}{24}.
\label{eq:modes}
\end{equation}
This is the cylinder convention of \cite{Bazhanov:1994ft}, $T(u)=-\frac{c}{24}+\sum_n
L_{-n}e^{inu}$, applied to both currents.
On converting \eqref{eq:bms} into field
language, with $\delta(\phi)$ the $2\pi$-periodic delta function gives
\begin{equation}
\begin{aligned}
[T(x),T(y)]&=2\pi i\Big[\big(T(x)+T(y)\big)\partial_x\delta(x-y)-\frac{c_L}{12}\partial_x^3\delta(x-y)\Big],\\
[T(x),M(y)]&=2\pi i\Big[\big(M(x)+M(y)\big)\partial_x\delta(x-y)-\frac{c_M}{12}\partial_x^3\delta(x-y)\Big],\\
[M(x),M(y)]&=0.
\end{aligned}
\label{eq:fieldalg}
\end{equation}
The shifts $-c_{L,M}/24$ in \eqref{eq:modes} are the Casimir energies and they remove a $\partial\delta$ term from \eqref{eq:fieldalg}. Time evolution along the
null direction is generated by $M_0$ and with
$\mathcal{O}(u)=e^{iuM_0}\mathcal{O}(0)e^{-iuM_0}$, one finds from \eqref{eq:bms}
\begin{equation}
T(u,\phi)=T(\phi)+u\,\partial_\phi M(\phi),\qquad M(u,\phi)=M(\phi),
\label{eq:udep}
\end{equation}
the familiar statement that the Carrollian stress tensor is at most linear in $u$.

\subsection{Normal ordering}
\label{sec:no}

Throughout, $\no{\cdots}$ denotes mode normal ordering following the convention of
\cite{Bazhanov:1994ft}. In a product of modes $A_{k_1}A_{k_2}\cdots A_{k_m}$, with each
$A$ equal to $L$ or $M$, the factors are rearranged so that the mode indices are
non-decreasing from left to right as
\begin{equation}
\no{A_{k_1}\cdots A_{k_m}}=A_{k_{\sigma(1)}}\cdots A_{k_{\sigma(m)}},\qquad
k_{\sigma(1)}\le\cdots\le k_{\sigma(m)} .
\end{equation}
The factors with equal index commute since
$[L_k,M_k]=0$ for $k\neq0$ and $[L_0,M_0]=0$. The weaker rule ``positive modes to the
right'' would leave the order of, say, $M_{-a}L_{-b}$ and $L_{-b}M_{-a}$ unspecified
and these differ by $(a-b)M_{-a-b}$. Normal ordering of a product of currents at
coincident points, such as $\no{T(\phi)M(\phi)}$ means the mode normal ordering of
every term of the double mode sum.

\subsection{Highest-weight modules}
\label{sec:hw}

A primary state is characterised by its superrotation and supertranslation weights as
\begin{equation}
L_0|h_L,h_M\rangle=h_L|h_L,h_M\rangle,\,\,M_0|h_L,h_M\rangle=h_M|h_L,h_M\rangle,\,\,
L_k|h_L,h_M\rangle=M_k|h_L,h_M\rangle=0\;\;(k>0).
\end{equation}
The highest-weight module $V_{h_L,h_M}$ is spanned by the Poincar\'e-Birkhoff-Witt
basis
\begin{equation}
M_{-m_1}\cdots M_{-m_r}\,L_{-l_1}\cdots L_{-l_s}\,|h_L,h_M\rangle,\qquad
m_1\ge\cdots\ge m_r>0,\quad l_1\ge\cdots\ge l_s>0,
\label{eq:pbw}
\end{equation}
which is graded by the level $N=\sum m_i+\sum l_j$ with $\dim V^{(N)}=\sum_{k}p(k)p(N-k)$ and
character $\sum_N\dim V^{(N)}q^N=\prod_{n\ge1}(1-q^n)^{-2}$. An important feature is that
$M_0$ is not diagonalisable on $V_{h_L,h_M}$: from $[M_0,L_{-n}]=nM_{-n}$,
\begin{equation}
M_0\,L_{-1}|h_L,h_M\rangle=h_M\,L_{-1}|h_L,h_M\rangle+M_{-1}|h_L,h_M\rangle,
\end{equation}
so $M_0=h_M+\mathcal{N}$ with $\mathcal{N}$ nilpotent on each level. This
property propagates to every charge built from $M$ and is the origin of the Jordan
structure found in \cref{sec:spectrum}.

\subsection{What counts as a charge}
\label{sec:selection}

A conserved charge is the integral over the circle of a local density built from $T$,
$M$ and their $\phi$-derivatives. This is a natural continuation of the discussions in \cite{Bazhanov:1994ft} for a CCFT. Independence of the slice i.e. of $u$ and
translation invariance in $\phi$ require
\begin{equation}
[M_0,I]=0,\qquad [L_0,I]=0 .
\label{eq:selection}
\end{equation}
The second condition is automatic for a density of definite spin integrated over the
circle, since it selects the terms of total mode number zero. The first condition is not automatic as $M_0$
acts on modes as the derivation $L_n\mapsto[M_0,L_n]=-nM_n$, $M_n\mapsto0$, and
\begin{equation}
\Big[M_0,\sum_{n}L_{-n}L_n\Big]=\sum_n n\,\big(M_{-n}L_n-L_{-n}M_n\big)\neq0,
\quad
\Big[M_0,\sum_n \no{L_nM_{-n}}\Big]=-\sum_n n\,M_nM_{-n}=0 .
\end{equation}
Thus $\int\no{T^2}$ is not conserved in Carrollian time while $\int\no{TM}$ is.
More generally, $[M_0,I]=0$ holds for any mode polynomial that is symmetric under
the simultaneous replacement of one $L$ by an $M$ in all positions, which is the case
for every polynomial that contains at most one $L$ per monomial and is symmetric in the
$M$ indices. This is the intrinsic reason why the Carrollian hierarchy consists of a
tower built from $M$ alone and a tower linear in $T$, and why no $\no{T^2}$-type charge
appears at spin four.

\subsection{The Carrollian contraction}
\label{sec:map}

The $\BMS$ algebra can be obtained through an In\"on\"u-Wigner contraction of $\Vir\oplus\Vir$, with
generators $\cL_n,\bcL_n$ and central charges $c,\bar c$. The contraction appropriate
to a null cylinder obtained as the ultra-relativistic limit $c_{\rm light}\to0$ of a
Lorentzian cylinder is \cite{Barnich:2006av}
\begin{equation}
L_n=\cL_n-\bcL_{-n},\qquad M_n=\eps\,(\cL_n+\bcL_{-n}),\qquad
c_L=c-\bar c,\qquad c_M=\eps\,(c+\bar c),\qquad \eps\to0,
\label{eq:URmap}
\end{equation}
which is the ultra-relativistic or Carrollian contraction. Here $u=\eps\,t$ and $\phi$ represents the angular coordinate. At finite $\eps$ the generators \eqref{eq:URmap} satisfy \eqref{eq:bms} except
for $[M_n,M_m]=\eps^2\big((n-m)L_{n+m}+\frac{c_L}{12}n(n^2-1)\delta_{n+m,0}\big)$ which we denote as algebra $\mathfrak{bms}_\eps$. Inverting \eqref{eq:URmap} gives
\begin{equation}
\cL_n=\tfrac12\Big(L_n+\frac{M_n}{\eps}\Big),\qquad
\bcL_{-n}=\tfrac12\Big(\frac{M_n}{\eps}-L_n\Big),\qquad
c=\tfrac12\Big(c_L+\frac{c_M}{\eps}\Big),\qquad
\bar c=\tfrac12\Big(\frac{c_M}{\eps}-c_L\Big).
\label{eq:URinverse}
\end{equation}

The map \eqref{eq:URmap} pairs $\cL_n$ with
$\bcL_{-n}$. Consequently a $\BMS$ highest-weight state, annihilated by all $L_{k>0}$
and $M_{k>0}$ is a state annihilated by $\cL_{k>0}$ and by $\bcL_{-k}$, $k>0$: a
highest-weight state of the holomorphic Virasoro algebra and a lowest-weight
state of the antiholomorphic one (the \emph{flipped vacuum}
\cite{Bagchi:2020fpr}). The standard CFT vacuum which is annihilated by
$\bcL_{k>0}$ is not a $\BMS$ highest-weight state under \eqref{eq:URmap} since
$L_k|h,\bar h\rangle=-\bcL_{-k}|h,\bar h\rangle\neq0$ for $k>0$. At fixed
$h_M=\eps(h+\bar h)$ it tends instead, in norm, to the rest-frame vector of an induced
representation \cite{Barnich:2014kra,Campoleoni:2016vsh}, on which the supertranslations
act by a character. The zero-momentum induced vacuum of the tensionless string is a
Neumann boundary state of the parent free bosons \cite{Bagchi:2019cay,Bagchi:2020fpr}
and satisfies the generalization of the conformal boundary condition \cite{Ishibashi:1988kg,Onogi:1988qk,Cardy:1989ir}
\begin{equation}
\big(\cL_n-\bcL_{-n}\big)|0\rangle_I=L_n|0\rangle_I=0\qquad\text{for all }n\in\mathbb Z .
\label{eq:ishibashi}
\end{equation}
When $c_{_{M}}=0$, this condition perfectly coincide with the constraints for familiar conformal boundary states (see \cite{Cardy:2004hm,Petkova:2000dv}, for example).
Since the charges we construct act on highest-weight modules, we quantise the
antiholomorphic sector on the Carrollian vacuum throughout, induced modules are
discussed in \cref{sec:discussion}. It is
convenient to introduce the variables adapted to the Carrollian vacuum \cite{Bagchi:2019unf,Bagchi:2020fpr}
\begin{equation}
\bcL'_n\equiv-\bcL_{-n},\qquad \bar c'\equiv-\bar c,
\label{eq:flip}
\end{equation}
which again satisfy the Virasoro algebra with central charge $\bar c'$ (the map
\eqref{eq:flip} is an automorphism of $\Vir$), and in which the Carrollian vacuum is an
ordinary highest-weight vacuum, $\bcL'_{k>0}|\,\cdot\,\rangle=0$. A Carrollian primary
$|h_L,h_M\rangle$ is then the state with $\cL_0=h$, $\bcL'_0=\bar h'$, and
\begin{equation}
h_L=h+\bar h'=h-\bar h,\qquad h_M=\eps\,(h-\bar h')=\eps\,(h+\bar h),
\label{eq:weights}
\end{equation}
where $\bar h=-\bar h'$ is the $\bcL_0$ eigenvalue: the familiar identification of
$h_L$ with the spin and $h_M$ with $\eps$ times the scaling dimension of the parent CFT
state. In the primed variables the contraction \eqref{eq:URmap} reads
\begin{equation}
L_n=\cL_n+\bcL'_n,\qquad M_n=\eps\,(\cL_n-\bcL'_n),\qquad
c_L=c+\bar c',\qquad c_M=\eps\,(c-\bar c'),
\label{eq:URprimed}
\end{equation}
with the same mode index on both sides, so that
\begin{equation}
\cL_n=\tfrac12\Big(L_n+\frac{M_n}{\eps}\Big),\qquad
\bcL'_n=\tfrac12\Big(L_n-\frac{M_n}{\eps}\Big),\qquad
c=\tfrac12\Big(c_L+\frac{c_M}{\eps}\Big),\qquad
\bar c'=\tfrac12\Big(c_L-\frac{c_M}{\eps}\Big).
\label{eq:URinverseP}
\end{equation}
Normal ordering with respect to the Carrollian vacuum is then ordinary normal ordering
in the variables $(\cL,\bcL')$, the highest-weight conditions match on both sides and
operator identities can be contracted term by term. This is the form in which we use the Carrollian contraction below.

\subsubsection*{KdV charges of the antiholomorphic sector} 

The quantum KdV charges of
the antiholomorphic Virasoro algebra, quantised on the Carrollian vacuum are the BLZ
polynomials in the primed modes as
\begin{equation}
\bar I'_{2n-1}\equiv I_{2n-1}(\bcL',\bar c'),
\label{eq:Ibarprime}
\end{equation}
normal-ordered in the sense of \cref{sec:no} with respect to $\bcL'$. They form an abelian
subalgebra of (a completion of) $U(\Vir)$, being the image of the BLZ subalgebra under
the automorphism \eqref{eq:flip}, and they are the antiholomorphic KdV charges relevant
for a CFT quantised on the Carrollian vacuum. Their relation to the standard charges
$\bar I_{2n-1}=I_{2n-1}(\bcL,\bar c)$ is instructive. Formally
$\bar I'_{2n-1}=I_{2n-1}(-\bcL_{-k},-\bar c)$ which is the BLZ polynomial in the
standard modes but anti-normal-ordered, reordering it produces divergent
constants. For $n=2$,
\begin{equation}
\bar I'_3=2\sum_{k\ge1}\bcL_k\bcL_{-k}+\bcL_0^2-\frac{\bar c-2}{12}\bcL_0+\frac{\bar c(5\bar c-22)}{2880}
=\bar I_3+2\sum_{k\ge1}\Big[2k\,\bcL_0+\frac{\bar c}{12}k(k^2-1)\Big]+\frac{\bcL_0}{3}-\frac{11\bar c}{720},
\label{eq:zeta}
\end{equation}
and with $\zeta$-function regularisation, $\sum_kk=-\frac1{12}$, $\sum_kk^3=\frac1{120}$,
the regularised sum $2\sum_{k\ge1}\Big[2k\,\bcL_0+\frac{\bar c}{12}k(k^2-1)\Big]$ equals $-\frac{\bcL_0}{3}+\frac{11\bar c}{720}$, so that
$\bar I'_3=\bar I_3$. Likewise $\bar I'_1=-\bar I_1$. At $n=3$ the reordering of the
anti-normal-ordered cubic sum generates double sums, and $\zeta$-function
regularisation is no longer unambiguous. What survives is the following: in any scheme in which the unrestricted sums take their
$\zeta$-values, $\sum_mm^k\to\zeta(-k)$, the eigenvalue of the reordered $\bar I'_5$
on a highest-weight state agrees with that of $-\bar I_5$ in all terms of degree two
and three in $(\bar h,\bar c)$, while the terms linear in $(\bar h,\bar c)$ depend on
how the parity-restricted sums (the odd-mode term and the $b>0$ part of the cubic) are
regularised, on the primary the residue is thus the eigenvalue of
$a\bar I_1+b$. This does not extend to an operator statement modulo lower charges: on
the descendant $\bcL_{-1}|\bar h\rangle$ the same scheme leaves an additional residue
$\frac43\bar h$, consistent with a term of the form $\sum_nf_n\bcL_{-n}\bcL_n$ which
would be invisible on the primary. We do not pursue this further: the quantum corrections of the Virasoro charges, formally subleading in
$\eps$ under \eqref{eq:URinverse} are regenerated on primaries by the reordering in
the way the Casimir energy $-c/24$ arises from $\zeta(-1)$, but only partly on
descendants and $\bar I'_{2n-1}$ as defined in
\eqref{eq:Ibarprime} is unambiguous and is all that the construction needs.
We do not use $\bar I_{2n-1}$ beyond the formal eigenvalue manipulation of
\cref{sec:general} in the rest of paper.

\subsubsection*{The Galilean contraction} 

A second contraction of $\Vir\oplus\Vir$ to the
same algebra \eqref{eq:bms} is the Galilean one of \cite{Bagchi:2009my},
$L_n=\cL_n+\bcL_n$, $M_n=\eps(\cL_n-\bcL_n)$, $c_L=c+\bar c$, $c_M=\eps(c-\bar c)$, which
in two dimensions is related to \eqref{eq:URmap} by the automorphism \eqref{eq:flip}
\cite{Bagchi:2009my,Bagchi:2012xr}. Comparing with \eqref{eq:URprimed}, the Galilean
contraction performed on the standard CFT vacuum is identical to the
ultra-relativistic contraction performed on the Carrollian vacuum, with $(\bcL,\bar c,\bar h)$ in
the former playing the role of $(\bcL',\bar c',\bar h')$ in the latter
\cite{Bagchi:2009pe}. 
All formulas below thus apply in either description: the distinction lies in the CFT states chosen for the contraction while the resulting Carrollian charges remain the same.

\section{Carrollian KdV charges via contraction}
\label{sec:contraction}

\subsection{The general structure}
\label{sec:general}

Let $I_{2n-1}(\cL,c)$ be the Virasoro KdV charge of spin $2n$ in the normalisation of
\cite{Bazhanov:1994ft} which can be written as a mode polynomial with the normal ordering of
\cref{sec:no}. The cases $n\le3$ are given in appendix \ref{app:BLZ}. Assign degree one to
every mode $\cL_k$ and to the central charge $c$, and degree zero to numbers. Then
$I_{2n-1}$ decomposes into homogeneous pieces as
\begin{equation}
I_{2n-1}(\cL,c)=\sum_{d=0}^{n}I^{(d)}_{2n-1}(\cL,c),
\label{eq:degree}
\end{equation}
where $I^{(n)}_{2n-1}$ is the top-degree part and coincides with the classical
charge transcribed to modes, while the lower pieces collect the quantum normal-ordering
corrections e.g. for $I_3$: $-\tfrac{2}{12}\cL_0+\tfrac{22c}{2880}$, for $I_5$: the
$\tfrac{11}{6}n^2-1$, $\tfrac32\sum\cL_{1-2r}\cL_{2r-1}$, $-\tfrac12\cL_0^2$,
$\tfrac{26c}{576}\cL_0$, $\ldots$ terms.

Substitute \eqref{eq:URinverseP} into $I_{2n-1}$ and into the antiholomorphic charge
$\bar I'_{2n-1}$ of \eqref{eq:Ibarprime}. A monomial of degree $d$ in $(\cL,c)$ becomes
$2^{-d}$ times an ordered product of $(L_k+M_k/\eps)$ and $(c_L+c_M/\eps)$ factors i.e.
a polynomial in $\eps^{-1}$ of degree $d$ whose $\eps^{-k}$ coefficient contains exactly
$k$ letters from $\{M_k,c_M\}$ and $d-k$ from $\{L_k,c_L\}$ in the original order. The
antiholomorphic charge is obtained by $M\to-M$, $c_M\to-c_M$. Hence
\begin{equation}
\eps^{\,n}\big(I_{2n-1}+(-1)^n\bar I'_{2n-1}\big)\quad\text{and}\quad
\eps^{\,n-1}\big(I_{2n-1}-(-1)^n\bar I'_{2n-1}\big)
\label{eq:combos}
\end{equation}
are polynomials in $\eps$: in the first, all powers $\eps^{-k}$ with $k\le n$ are
compensated, in the second, the only term, $\eps^{-n}$ from $d=n$, $k=n$,
cancels because its coefficient is $1-(-1)^n(-1)^n=0$. Let $\Dpol$ be the derivation
on ordered mode polynomials that replaces one letter $M_k$ by $L_k$, or $c_M$ by
$c_L$, summed over all positions. Reading off the $\eps^0$ terms of \eqref{eq:combos}
gives the Carrollian KdV charges in closed form as follows
\begin{align}
I^{M}_{2n-1}&\equiv\lim_{\eps\to0}\eps^{\,n}\big(I_{2n-1}+(-1)^n\bar I'_{2n-1}\big)
=2^{1-n}\,I^{(n)}_{2n-1}\Big|_{\cL_k\to M_k,\;c\to c_M},
\label{eq:IM-general}\\[2pt]
I^{L,(\eps)}_{2n-1}&\equiv\lim_{\eps\to0}\eps^{\,n-1}\big(I_{2n-1}-(-1)^n\bar I'_{2n-1}\big)
=2^{1-n}\Big(\Dpol\,I^{(n)}_{2n-1}+2\,I^{(n-1)}_{2n-1}\Big)\Big|_{\cL_k\to M_k,\;c\to c_M}.
\label{eq:IL-general}
\end{align}
and the operators $\{I^M_{2n-1},I^{L,(\eps)}_{2n-1}\}_{n\ge1}$ mutually commute in
$\bms$. The expressions follow from counting: in \eqref{eq:IM-general} the $\eps^0$ term comes
from $d=n$, $k=n$, with coefficient $2^{-n}(1+(-1)^n(-1)^n)=2^{1-n}$. In
\eqref{eq:IL-general} from $d=n$, $k=n-1$, with coefficient
$2^{-n}(1-(-1)^n(-1)^{n-1})=2^{1-n}$ and all placements of the single $L$ (or $c_L$)
letter, which is $\Dpol$, and from $d=n-1$, $k=n-1$, with coefficient
$2^{1-n}(1-(-1)^n(-1)^{n-1})=2^{2-n}$. For commutativity, note that the combinations
\eqref{eq:combos} commute identically in $\eps$ inside $\Vir\oplus\Vir$, since
$[I_{2n-1},I_{2m-1}]=[\bar I'_{2n-1},\bar I'_{2m-1}]=0$ and the two factors commute.
Expressed through $L,M$ they are elements of $\mathfrak{bms}_\eps$, which differs from
$\bms$ only by the $O(\eps^2)$ bracket $[M_n,M_m]$. Both combinations are
$P+O(\eps)$ with $P$ the $\eps^0$ term, so their $\mathfrak{bms}_\eps$ commutator equals
their $\bms$ commutator up to $O(\eps)$. Vanishing for all $\eps$ then forces
$[P_n,P_m]_{\bms}=0$. The infinite mode sums act on any vector of a highest-weight module
by finitely many terms, so the argument is valid on $V_{h_L,h_M}$ for all weights.

Three comments are in order. First, the supertranslation tower is the top-degree i.e. classical part of the Virasoro charge: no quantum correction of the Virasoro
charge ever reaches it. This is consistent with $[M_n,M_m]=0$ which removes all ordering
ambiguities from polynomials in $M$. Second, the mixed tower does receive quantum
corrections through $I^{(n-1)}_{2n-1}$ and these are not removable by changing the
normal ordering which we show in \cref{sec:spin6} that they are needed for commutativity.
Third, the charges obtained from the Virasoro ones are canonical only up to the
addition of lower charges of the same towers and we find it convenient to shift
$I^{L,(\eps)}_{2n-1}$ by such terms. The shifted charges denoted $I^L_{2n-1}$ without
superscript are those whose eigenvalues on primaries factorise (\cref{sec:primaries}).

There is a useful formal counterpart of \eqref{eq:IM-general}-\eqref{eq:IL-general} in terms of the standard
antiholomorphic charges $\bar I_{2n-1}=I_{2n-1}(\bcL,\bar c)$ and the inverse map
\eqref{eq:URinverse} in the original variables. Let $P_{2n-1}(h,c)$ be the eigenvalue polynomial of
$I_{2n-1}$ on a Virasoro primary, and substitute into
\begin{equation}
\eps^{\,n}\big(P_{2n-1}(h,c)+P_{2n-1}(\bar h,\bar c)\big),\qquad
\eps^{\,n-1}\big(P_{2n-1}(h,c)-P_{2n-1}(\bar h,\bar c)\big)
\label{eq:formal}
\end{equation}
the identification \eqref{eq:weights}, i.e.\ $h=\tfrac12(h_L+h_M/\eps)$,
$\bar h=\tfrac12(h_M/\eps-h_L)$, $c=\tfrac12(c_L+c_M/\eps)$,
$\bar c=\tfrac12(c_M/\eps-c_L)$. A homogeneous piece $P^{(d)}$ of degree $d$ in $(h,c)$
contributes to the sum $2^{1-d}P^{(d)}(Y/\eps)+O(\eps^{2-d})$ and to the difference
$2^{1-d}\eps^{1-d}\,X\!\cdot\!\partial P^{(d)}(Y)+O(\eps^{3-d})$, with $X=(h_L,c_L)$,
$Y=(h_M,c_M)$, so that every $d<n$ drops out of \eqref{eq:formal} as $\eps\to0$: the
supertranslation tower is the contraction of the sum of the holomorphic and
antiholomorphic eigenvalues and the mixed tower that of their difference, in
parallel with $M_n\propto\cL_n+\bcL_{-n}$ and $L_n=\cL_n-\bcL_{-n}$. Since
$P^{(n)}_{2n-1}=(h-\tfrac c{24})^n$ one finds
\begin{equation}
\lim_{\eps\to0}\eqref{eq:formal}=\Big(2^{1-n}\lambda_{M,1}^{\,n},\;\;n\,2^{1-n}\lambda_{L,1}\lambda_{M,1}^{\,n-1}\Big),
\qquad \lambda_{L,1}=h_L-\frac{c_L}{24},\quad\lambda_{M,1}=h_M-\frac{c_M}{24},
\label{eq:formal-eigen}
\end{equation}
with no lower-degree terms at all. This is not the action of an operator on a
state, since a Virasoro primary of the standard CFT is not a Carrollian primary
(\cref{sec:map}), and indeed it differs from the eigenvalue of $I^{L,(\eps)}_{2n-1}$ on
$|h_L,h_M\rangle$, which contains $2^{2-n}P^{(n-1)}_{2n-1}(h_M,c_M)$ because the
automorphism \eqref{eq:flip} reverses the sign of the degree-$(n-1)$ piece. But it does select, within the family of
\eqref{eq:IM-general}-\eqref{eq:IL-general} modulo lower charges, a distinguished representative: the charge
$I^L_{2n-1}$ whose eigenvalue on primaries is \eqref{eq:formal-eigen}. This
representative exists for every $n$: the admixture $2^{2-n}P^{(n-1)}_{2n-1}(h_M,c_M)$
is a homogeneous polynomial of degree $n-1$ in $(h_M,c_M)$ and therefore expands
uniquely as $\sum_{k=0}^{n-1}a_kc_M^{\,n-1-k}\lambda_{M,1}^{\,k}$, i.e.\ as a linear
combination of the primary eigenvalues of the supertranslation charges,
$\lambda_{M,1}^{\,k}=2^{k-1}\lambda_{M,2k-1}$ for $1\le k\le n-1$, and a constant, subtracting the
corresponding operators from $I^{L,(\eps)}_{2n-1}$ gives $I^L_{2n-1}$. These are the
representatives used in the rest of the paper. For $n\le3$ they are
\eqref{eq:IL3} and \eqref{eq:IL5} below, and \cref{sec:primaries} confirms
\eqref{eq:formal-eigen} on them directly. The existence of this representative as a local charge relies on the lower charges being available for the admixture,
for the Carrollian $W_3$-algebra of \cref{sec:WN} which has no spin-four charge, it is
not (\cref{sec:W3charges}).

\subsection{Spin two}

With $I_1=\cL_0-\frac{c}{24}$ which has only a top-degree part, and then using \eqref{eq:IM-general}
and \eqref{eq:IL-general} gives
\begin{equation}
I^L_1=\lim_{\eps\to0}\big(I_1+\bar I'_1\big)=\lim_{\eps\to0}\big(I_1-\bar I_1\big)=L_0-\frac{c_L}{24},
\qquad
I^M_1=\lim_{\eps\to0}\eps\big(I_1-\bar I'_1\big)=\lim_{\eps\to0}\eps\big(I_1+\bar I_1\big)=M_0-\frac{c_M}{24}.
\label{eq:I1}
\end{equation}

\subsection{Spin four}

The KdV charge for $n=2$ in CFT is given by \cite{Bazhanov:1994ft}
\begin{equation}
\begin{gathered}
I_3=2\sum_{k\ge1}\cL_{-k}\cL_k+\cL_0^2-\frac{c+2}{12}\cL_0+\frac{c(5c+22)}{2880},\\
I^{(2)}_3=2\sum_{k\ge1}\cL_{-k}\cL_k+\cL_0^2-\frac{c}{12}\cL_0+\frac{c^2}{576},
\qquad
I^{(1)}_3=-\frac{\cL_0}{6}+\frac{11c}{1440}.
\end{gathered}
\label{eq:I3cft}
\end{equation}
Now introduce the shorthand
\begin{equation}
P_n\equiv M_{-n}M_n,\qquad S_n\equiv L_{-n}M_n+M_{-n}L_n\qquad(n\ge1).
\end{equation}
Then \eqref{eq:IM-general} gives the following
\begin{equation}
I^M_3=\frac12 M_0^2+\sum_{n\ge1}P_n-\frac{c_M}{24}M_0+\frac{c_M^2}{1152},
\label{eq:IM3}
\end{equation}
and \eqref{eq:IL-general}, using $\Dpol(M_{-k}M_k)=S_k$, $\Dpol M_0^2=2L_0M_0$,
$\Dpol(c_MM_0)=c_LM_0+c_ML_0$, $\Dpol c_M^2=2c_Lc_M$,
\begin{equation}
I^{L,(\eps)}_3=L_0M_0+\sum_{n\ge1}S_n-\frac{c_M}{24}L_0-\frac{c_L+4}{24}M_0+\frac{c_M(5c_L+22)}{2880}
=I^L_3-\frac16 I^M_1+\frac{c_M}{1440},
\label{eq:IL3eps}
\end{equation}
where we have defined the shifted charge
\begin{equation}
I^L_3=L_0M_0+\sum_{n\ge1}S_n-\frac{c_M}{24}L_0-\frac{c_L}{24}M_0+\frac{c_Lc_M}{576},
\label{eq:IL3}
\end{equation}
which is the one we recover intrinsically. The quantum term $-\tfrac{2}{12}\cL_0$ of
the Virasoro charge survives the contraction as the $-\tfrac16 M_0$ in
\eqref{eq:IL3eps}, but only as a multiple of the lower charge $I^M_1$. Note that the sums
in \eqref{eq:IM3} and \eqref{eq:IL3} carry coefficient one: $2\sum\cL_{-k}\cL_k$
contributes $2\cdot\tfrac12(M_{-k}M_k)$ and $2\cdot\tfrac12 S_k$ respectively.

\subsection{Spin six}
\label{sec:spin6-contr}

The Virasoro charge $I_5$ and its degree decomposition are given in
\eqref{eq:I5cft}-\eqref{eq:I5deg}. On applying \eqref{eq:IM-general} with the substitution $\cL\to M$, $c\to c_M$ in $I^{(3)}_5$ yields
\begin{equation}
I^M_5=\frac14\sum_{k_1+k_2+k_3=0}\no{M_{k_1}M_{k_2}M_{k_3}}
+\frac{c_M}{24}\sum_{n\ge1}(n^2-\tfrac32)\,P_n
-\frac{c_M}{32}M_0^2+\frac{c_M^2}{768}M_0-\frac{c_M^3}{55296}.
\label{eq:IM5}
\end{equation}
For the mixed tower, the polarisation of $I^{(3)}_5$ gives
\begin{equation}
\begin{aligned}
2^{-2}\Dpol I^{(3)}_5\Big|_{\to M}
={}&\frac34\sum_{k_1+k_2+k_3=0}\no{M_{k_1}M_{k_2}L_{k_3}}
+\frac{c_L}{24}\sum_{n\ge1}(n^2-\tfrac32)P_n
+\frac{c_M}{24}\sum_{n\ge1}(n^2-\tfrac32)S_n\\
&-\frac{c_L}{32}M_0^2-\frac{c_M}{16}L_0M_0+\frac{c_Lc_M}{384}M_0+\frac{c_M^2}{768}L_0-\frac{c_Lc_M^2}{18432},
\end{aligned}
\label{eq:IL5cl}
\end{equation}
which is the classical mixed charge in mode form while the subleading piece contributes
\begin{equation}
2^{-1}I^{(2)}_5\Big|_{\to M}
=\sum_{n\ge1}\Big(\frac{11}{12}n^2-\frac12\Big)P_n+\frac34\sum_{r\ge1}P_{2r-1}
-\frac14 M_0^2+\frac{13c_M}{576}M_0-\frac{151c_M^2}{290304}.
\label{eq:Delta}
\end{equation}
Separating from \eqref{eq:Delta} an admixture of lower charges,
\begin{equation}
\Delta_0-\frac12 I^M_3+\frac{c_M}{576}I^M_1-\frac{c_M^2}{72576},
\qquad
\Delta_0\equiv\frac{11}{12}\sum_{n\ge1}n^2P_n+\frac34\sum_{r\ge1}P_{2r-1},
\label{eq:Delta0}
\end{equation}
we define the shifted mixed charge as the sum of \eqref{eq:IL5cl} and $\Delta_0$ as
\begin{equation}
\begin{aligned}
I^L_5={}&\frac34\sum_{k_1+k_2+k_3=0}\no{M_{k_1}M_{k_2}L_{k_3}}
+\sum_{n\ge1}\Big(\frac{c_L+22}{24}n^2-\frac{c_L}{16}\Big)P_n
+\frac{c_M}{24}\sum_{n\ge1}(n^2-\tfrac32)S_n\\
&+\frac34\sum_{r\ge1}P_{2r-1}
-\frac{c_L}{32}M_0^2-\frac{c_M}{16}L_0M_0+\frac{c_Lc_M}{384}M_0+\frac{c_M^2}{768}L_0-\frac{c_Lc_M^2}{18432}
\end{aligned},
\label{eq:IL5}
\end{equation}
with
\begin{equation}
I^{L,(\eps)}_5=I^L_5-\frac12 I^M_3+\frac{c_M}{576}I^M_1-\frac{c_M^2}{72576}.
\label{eq:IL5eps}
\end{equation}
The two terms of $\Delta_0$ are the Carrollian images of the $\tfrac{11}{6}n^2$ and
$\tfrac32\sum\cL_{1-2r}\cL_{2r-1}$ terms of \eqref{eq:I5cft}, and the replacement
$c_L\to c_L+22$ in the coefficient of $n^2P_n$ mirrors $(c+11)/6$ in the Virasoro
charge. In the language of densities, $\Delta_0$ is the statement that the quantum
density of the mixed tower is not $\frac34\no{TM^2}+\frac{c_L}{48}\no{(M')^2}+\frac{c_M}{24}\no{T'M'}$
but the contraction of $T_6=\no{T^3}+\frac{c+2}{12}\no{(T')^2}$, namely
\begin{equation}
\frac34\,TM^2+\frac{c_L+4}{48}\,(M')^2+\frac{c_M}{24}\,T'M'
\label{eq:density6}
\end{equation}
in the normal ordering inherited from the CFT. Converting that ordering to the mode
ordering of \cref{sec:no} produces the remaining $\tfrac34 n^2P_n$ and odd-mode terms,
exactly as the conversion of $\no{T^3}$ produces $(\tfrac{3}{2}n^2-1)\cL_{-n}\cL_n$ and
$\tfrac32\sum\cL_{1-2r}\cL_{2r-1}$ in \eqref{eq:I5cft}. The odd-mode term has no local
density, but it is required: without $\Delta_0$ the charge does not commute with
$I^L_3$ (\cref{sec:spin6}).
From \eqref{eq:IM-general}-\eqref{eq:IL-general} and the fact that the admixtures in \eqref{eq:IL3eps} and
\eqref{eq:IL5eps} are themselves charges, the six operators
$I^L_1,I^M_1,I^L_3,I^M_3,I^L_5,I^M_5$ mutually commute.

\section{Intrinsic construction on the Carrollian cylinder}
\label{sec:intrinsic}

We now construct the charges directly on the $\BMS$ cylinder without reference to a
relativistic parent, as spatial integrals of local densities,
\begin{equation}
I^{L,M}_{2n-1}=\int_0^{2\pi}\frac{\dd\phi}{2\pi}\,U^{L,M}_{2n}(\phi),
\end{equation}
with $U_{2n}$ a normal-ordered differential polynomial of spin $2n$ in $T$ and $M$ which is subjected to the conservation condition \eqref{eq:selection} and to mutual commutativity.

\subsection{Spin two}

The densities are the currents themselves, $U^L_2=T$, $U^M_2=M$, which are linear in
the generators so that no ordering issue arises. Integrating \eqref{eq:modes} over the
circle projects onto the zero modes,
\begin{equation}
I^L_1=\int_0^{2\pi}\frac{\dd\phi}{2\pi}T(\phi)=L_0-\frac{c_L}{24},\qquad
I^M_1=\int_0^{2\pi}\frac{\dd\phi}{2\pi}M(\phi)=M_0-\frac{c_M}{24},
\label{eq:field-I1}
\end{equation}
where we have used the fact that spatial integration acts as a Kronecker delta ($\delta_{n,0}$) which completely annihilates all oscillating modes ($n \neq 0$),
\begin{equation}
    \int_0^{2\pi} \frac{d\phi}{2\pi} e^{-in\phi} = \delta_{n,0}.
\end{equation}
We observe that the result \eqref{eq:field-I1} matches with \eqref{eq:I1}. $I^M_1$ is the Carrollian Hamiltonian and $I^L_1$ the
angular momentum.

\subsection{Spin four}
\label{sec:spin4}

For $n=2$, the local spin-four operators are $\no{T^2}$, $\no{TM}$, $\no{M^2}$ and the total
derivatives $\partial^2_\phi T$, $\partial^2_\phi M$ which integrate to zero.
$\int\no{T^2}$ is excluded by the conservation condition \eqref{eq:selection} as shown
in \cref{sec:selection}. The two remaining densities,
\begin{equation}
U^L_4(\phi)=\no{T(\phi)M(\phi)},\qquad U^M_4(\phi)=\tfrac12\no{M(\phi)^2},
\label{eq:U4}
\end{equation}
are normalised as in \cite{Bazhanov:1994ft} where $T_4=\no{T^2}$.

\paragraph{Mixed charge:} Now using \eqref{eq:modes} in \eqref{eq:U4},
\begin{equation}
U^L_4(\phi)=\sum_{n,m}\no{L_nM_m}\,e^{-i(n+m)\phi}
-\frac{c_M}{24}\sum_nL_ne^{-in\phi}-\frac{c_L}{24}\sum_mM_me^{-im\phi}+\frac{c_Lc_M}{576},
\end{equation}
and the integral over the circle selects $n+m=0$:
\begin{equation}
I^L_3=\sum_{n}\no{L_nM_{-n}}-\frac{c_M}{24}L_0-\frac{c_L}{24}M_0+\frac{c_Lc_M}{576}
=L_0M_0+\sum_{n\ge1}S_n-\frac{c_M}{24}L_0-\frac{c_L}{24}M_0+\frac{c_Lc_M}{576},
\end{equation}
since $\no{L_{-n}M_n}=L_{-n}M_n$ and $\no{L_nM_{-n}}=M_{-n}L_n$ for $n>0$. This matches with result obtained by Carrollian contraction \eqref{eq:IL3}.

\paragraph{Supertranslation charge:} Similarly we have
\begin{equation}
U^M_4(\phi)=\frac12\sum_{n,m}M_nM_m\,e^{-i(n+m)\phi}-\frac{c_M}{24}\sum_nM_ne^{-in\phi}+\frac{c_M^2}{1152},
\end{equation}
so that
\begin{equation}
I^M_3=\frac12\sum_nM_nM_{-n}-\frac{c_M}{24}M_0+\frac{c_M^2}{1152}
=\frac12M_0^2+\sum_{n\ge1}P_n-\frac{c_M}{24}M_0+\frac{c_M^2}{1152},
\end{equation}
which is \eqref{eq:IM3}. No normal ordering is needed for polynomials in $M$.

The absence of the $\tfrac{2}{12}$-type terms of \eqref{eq:I3cft} is a consequence of
using mode normal ordering from the beginning and the contraction reproduces these charges up
to the lower-charge admixture displayed in \eqref{eq:IL3eps}.

\subsection{Spin six}
\label{sec:spin6}

At spin six the most general parity-even local densities modulo total derivatives
are
\begin{equation}
U^L_6=A\,\no{TM^2}+B\,\no{(\partial_\phi M)^2}+C\,\no{\partial_\phi T\,\partial_\phi M},
\qquad
U^M_6=a\,\no{M^3}+b\,\no{(\partial_\phi M)^2},
\label{eq:U6ansatz}
\end{equation}
where $\no{T^2M}$, $\no{T^3}$ and $\no{(\partial T)^2}$ are excluded by
\eqref{eq:selection}. We fix $A=\tfrac34$, $a=\tfrac14$ to match \eqref{eq:I5cft} and
determine the derivative coefficients by requiring commutativity with the spin-four
charges.

\paragraph{Supertranslation tower:}
Since all $M$-modes commute, $\no{M^3}=M^3$ and the computation can be done with the
field algebra \eqref{eq:fieldalg} without ordering subtleties. For a functional
$F[M]=\int\frac{\dd y}{2\pi}f(M,M',\ldots)(y)$ one has
\begin{equation}
\big[I^L_3,F\big]=\int\frac{\dd x}{2\pi}\int\frac{\dd y}{2\pi}\,T(x)\,[M(x),f(y)]
+\int\frac{\dd x}{2\pi}\int\frac{\dd y}{2\pi}\,[T(x),f(y)]\,M(x),
\end{equation}
where the first term vanishes. Using \eqref{eq:fieldalg} and integrating by parts,
\begin{equation}
\Big[I^L_3,\int\frac{\dd y}{2\pi}M^3\Big]=3i\,\frac{c_M}{12}\int\frac{\dd x}{2\pi}\,(M')^3,
\qquad
\Big[I^L_3,\int\frac{\dd y}{2\pi}(M')^2\Big]=-3i\int\frac{\dd x}{2\pi}\,(M')^3 .
\label{eq:commM}
\end{equation}
Since every operator appearing here is a polynomial in the commuting modes $M_n$,
this computation is exact at the quantum level and coincides with the classical one,
\eqref{eq:dI5M} below. The second commutator shows that $\int(M')^2$ is the only local
quadratic operator that can cancel the first and cancellation requires
\begin{equation}
3a\,\frac{c_M}{12}-3b=0\qquad\Longrightarrow\qquad b=a\,\frac{c_M}{12}=\frac{c_M}{48}.
\label{eq:bfix}
\end{equation}
Now expanding $M=\big(\sum_nM_ne^{-in\phi}\big)-\frac{c_M}{24}$ in $U^M_6$ and integrating gives
\begin{align}
\int\frac{\dd\phi}{2\pi}M^3
&=\sum_{k_1+k_2+k_3=0}M_{k_1}M_{k_2}M_{k_3}
-\frac{c_M}{8}\Big(M_0^2+2\sum_{n\ge1}P_n\Big)+\frac{c_M^2}{192}M_0-\frac{c_M^3}{13824},\\
\int\frac{\dd\phi}{2\pi}(\partial_\phi M)^2&=\sum_{n}n^2M_nM_{-n}=2\sum_{n\ge1}n^2P_n,
\end{align}
and multiplying by $a=\tfrac14$, $b=\tfrac{c_M}{48}$ reproduces \eqref{eq:IM5} exactly.
Thus the supertranslation tower is given by its classical density as expected from
\eqref{eq:IM-general}-\eqref{eq:IL-general}.

\paragraph{Mixed tower:}
On repeating the same steps for $U^L_6$ with the classical values
$B=\tfrac{c_L}{48}$, $C=\tfrac{c_M}{24}$ which are the ones selected by conservation under
the classical flow \cref{sec:classical} gives, after expanding
$T$ and $M$ as
\begin{equation}
\begin{aligned}
\int\frac{\dd\phi}{2\pi}\,3\no{TM^2}
={}&3\sum_{k_1+k_2+k_3=0}\no{M_{k_1}M_{k_2}L_{k_3}}
-\frac{c_M}{4}\Big(L_0M_0+\sum_{n\ge1}S_n\Big)-\frac{c_L}{8}\Big(M_0^2+2\sum_{n\ge1}P_n\Big)\\
&+\frac{c_M^2}{192}L_0+\frac{c_Lc_M}{96}M_0-\frac{c_Lc_M^2}{4608},
\end{aligned}
\end{equation}
\begin{equation}
\frac{c_M}{6}\int\frac{\dd\phi}{2\pi}\no{\partial_\phi T\,\partial_\phi M}
=\frac{c_M}{6}\sum_{n\ge1}n^2S_n,
\qquad
\frac{c_L}{12}\int\frac{\dd\phi}{2\pi}\no{(\partial_\phi M)^2}=\frac{c_L}{6}\sum_{n\ge1}n^2P_n,
\end{equation}
and after multiplication by $\tfrac14$, precisely the classical mode charge
\eqref{eq:IL5cl} which we denote $I^{L,\mathrm{cl}}_5$. Unlike the supertranslation
case, $I^{L,\mathrm{cl}}_5$ \emph{does not commute} with $I^L_3$. Acting on the simplest
level-two states one finds by direct use of \eqref{eq:bms},
\begin{equation}
\begin{aligned}
\big[I^L_3,I^{L,\mathrm{cl}}_5\big]L_{-2}|h_L,h_M\rangle&=-3\,(c_M+8h_M)\,M_{-1}^2|h_L,h_M\rangle,\\
\big[I^L_3,I^{L,\mathrm{cl}}_5\big]L_{-1}^2|h_L,h_M\rangle&=\big(48h_M^2M_{-2}-36h_MM_{-1}^2\big)|h_L,h_M\rangle,
\end{aligned}
\label{eq:failure}
\end{equation}
and similar non-vanishing results on other states of level $\ge2$ containing a
superrotation oscillator (the commutator vanishes on the states
$M_{-m_1}\cdots M_{-m_r}L_{-1}|h_L,h_M\rangle$, and of course on the supertranslation
descendants).
The reason is that for the mixed density the field-algebra manipulation above is no
longer ordering-free: $\no{TM^2}$ contains the non-commuting pair $(T,M)$, and the
quantum Leibniz rule generates contact terms. Adding to the ansatz the most general
quadratic correction compatible with \eqref{eq:selection}, namely
$\sum_n\alpha_nP_n+\beta M_0^2+\gamma M_0+\delta$, and demanding
$[I^L_3,I^L_5]=[I^M_3,I^L_5]=0$ on the module fixes all differences $\alpha_n-\alpha_m$
uniquely. The common shift of the $\alpha_n$ together with $\beta$ is the admixture of
$I^M_3$ (locality ties $\beta$ to it, since the only local density with these modes is
$\no{M^2}$), and $\gamma,\delta$ are the admixture of $I^M_1$ and a constant. With the
admixture removed the correction is $\Delta_0$ of \eqref{eq:Delta0}:
\begin{equation}
I^L_5=I^{L,\mathrm{cl}}_5+\Delta_0,\qquad
\Delta_0=\frac{11}{12}\sum_{n\ge1}n^2P_n+\frac34\sum_{r\ge1}P_{2r-1},
\end{equation}
which matches with \eqref{eq:IL5}. The intrinsic construction
therefore reproduces the contraction result and in particular confirms that the quantum
correction to the mixed tower is genuine.

\paragraph{Conservation and spin:}
All six charges satisfy \eqref{eq:selection}: $[L_0,I]=0$ because each term has total
mode number zero and $[M_0,I]=0$ because the derivation $L_n\mapsto-nM_n$, applied to
the symmetric triple sums and to $S_n$, produces expressions odd under $n\to-n$ or
symmetric sums $\sum k_i\,M_{k_1}M_{k_2}M_{k_3}$ that vanish by relabelling. The charges
are thus independent of the slice $u$, as required for a conserved charge even though
$T(u,\phi)$ itself depends on $u$ through \eqref{eq:udep}.

\section{Spectrum of the Carrollian KdV charges}
\label{sec:spectrum}

\subsection{Primary states}
\label{sec:primaries}

On $|h_L,h_M\rangle$ every term containing a positive mode annihilates the state, so
only zero modes and constants contribute. With
\begin{equation}
\lambda_{L,1}=h_L-\frac{c_L}{24},\qquad \lambda_{M,1}=h_M-\frac{c_M}{24},
\end{equation}
one can reads off eigenvalues from \eqref{eq:IM3}, \eqref{eq:IL3}, \eqref{eq:IM5} and \eqref{eq:IL5} as
\begin{equation}
\begin{aligned}
\lambda_{L,3}&=h_Lh_M-\frac{c_M}{24}h_L-\frac{c_L}{24}h_M+\frac{c_Lc_M}{576}=\lambda_{L,1}\lambda_{M,1},\\
\lambda_{M,3}&=\frac12 h_M^2-\frac{c_M}{24}h_M+\frac{c_M^2}{1152}=\frac12\lambda_{M,1}^2,\\
\lambda_{L,5}&=\frac34 h_Lh_M^2-\frac{c_M}{16}h_Lh_M-\frac{c_L}{32}h_M^2+\frac{c_M^2}{768}h_L+\frac{c_Lc_M}{384}h_M-\frac{c_Lc_M^2}{18432}\\
&=\frac34\lambda_{L,1}\lambda_{M,1}^2,\\
\lambda_{M,5}&=\frac14 h_M^3-\frac{c_M}{32}h_M^2+\frac{c_M^2}{768}h_M-\frac{c_M^3}{55296}=\frac14\lambda_{M,1}^3 .
\end{aligned}
\label{eq:primary-eigen}
\end{equation}
The triple sums reduce to their all-zero-mode term, $M_0^3$ and $M_0^2L_0$ and the
correction $\Delta_0$ does not contribute on primaries. The factorisation is a
Carrollian feature with no Virasoro analogue: the Virasoro eigenvalue
$h^2-\frac{c+2}{12}h+\frac{c(5c+22)}{2880}$ does not factorise, and only its top-degree
part equals $(h-\frac{c}{24})^2$. Indeed, since the top-degree part of the Virasoro
eigenvalue of $I_{2n-1}$ is the classical charge evaluated on the constant profile
$T=h-\frac{c}{24}$, namely $(h-\frac c{24})^n$, \eqref{eq:IM-general}-\eqref{eq:IL-general} give for all $n$
\begin{equation}
\lambda_{M,2n-1}=2^{1-n}\lambda_{M,1}^{\,n},\qquad
\lambda^{(\eps)}_{L,2n-1}=n\,2^{1-n}\lambda_{L,1}\lambda_{M,1}^{\,n-1}\;+\;2^{2-n}P^{(n-1)}_{2n-1}(h_M,c_M),
\label{eq:general-eigen}
\end{equation}
where $\lambda^{(\eps)}_{L,2n-1}$ is the eigenvalue of $I^{L,(\eps)}_{2n-1}$, the last
term is of lower degree in $(h_M,c_M)$ and, for $n\le3$, is precisely the lower-charge
admixture of \eqref{eq:IL3eps} and \eqref{eq:IL5eps}. The charges $I^L_{2n-1}$ without
superscript are the representatives for which it is absent,
$\lambda_{L,2n-1}=n\,2^{1-n}\lambda_{L,1}\lambda_{M,1}^{\,n-1}$, equivalently those
whose primary eigenvalues are the formal contraction \eqref{eq:formal-eigen} of the
Virasoro eigenvalues (\cref{sec:general}). On primaries, therefore, the whole hierarchy is determined by the
two spin-two charges.
This is already visible classically: on a constant profile all higher Hamiltonians are
powers of the lowest ones. The quantum content of the hierarchy lies entirely in its
action on descendants.

\subsection{Descendants: Jordan blocks and generalised eigenvalues}
\label{sec:descendants}

Since $M_0=h_M+\mathcal N$ with $\mathcal N$ nilpotent (\cref{sec:hw}), none of the
charges is diagonalisable on $V_{h_L,h_M}$. At level one, in the basis
$\{L_{-1}|h_L,h_M\rangle,\;M_{-1}|h_L,h_M\rangle\}$, a direct computation using
\eqref{eq:bms} gives
\begin{equation}
\begin{aligned}
I^L_3\,L_{-1}|h\rangle&=\Lambda^{(1)}_{L,3}\,L_{-1}|h\rangle+\Big(3h_L+1-\frac{c_L}{24}\Big)M_{-1}|h\rangle,
& I^L_3\,M_{-1}|h\rangle&=\Lambda^{(1)}_{L,3}\,M_{-1}|h\rangle,\\
I^M_3\,L_{-1}|h\rangle&=\lambda_{M,3}\,L_{-1}|h\rangle+\Big(3h_M-\frac{c_M}{24}\Big)M_{-1}|h\rangle,
& I^M_3\,M_{-1}|h\rangle&=\lambda_{M,3}\,M_{-1}|h\rangle,
\end{aligned}
\label{eq:level1}
\end{equation}
with
\begin{equation}
\Lambda^{(1)}_{L,3}=\lambda_{L,3}(h_L+1,h_M)+2h_M=\lambda_{L,3}+\lambda_{M,1}+2h_M .
\end{equation}
Both charges form a single $2\times2$ Jordan block with a single generalised
eigenvalue. The same is true of $I^L_5$ and $I^M_5$ at level one with generalised
eigenvalues $\lambda_{L,5}+\tfrac34\lambda_{M,1}^2+3h_M^2-\tfrac{c_M}{24}h_M$ and
$\lambda_{M,5}$. The off-diagonal entries vanish only at special weights e.g.
$h_M=c_M/72$ for $I^M_3$.

The structure at higher level is the following. Call the \emph{oscillator content}
of a basis vector \eqref{eq:pbw} the multiset
$\{n_i\}=\{m_1,\ldots,m_r,l_1,\ldots,l_s\}$, a partition of $N$, irrespective of which
oscillators are of $L$- and which of $M$-type. On $V^{(N)}_{h_L,h_M}$ each Carrollian
KdV charge is triangular with respect to the
filtration by the number of $L$-type oscillators, refined by the partial order of
refinement of partitions. Its generalised eigenvalue on a basis vector of oscillator
content $\{n_i\}\vdash N$ is a polynomial in $(h_L,h_M,c_L,c_M)$ that depends on the
vector only through $\{n_i\}$ and is additive over the oscillators:
\begin{align}
I^M_{2n-1}&:\quad \lambda_{M,2n-1}\qquad\text{(independent of the level)},
\label{eq:genM}\\
I^L_1&:\quad \lambda_{L,1}+N,\\
I^L_3&:\quad \lambda_{L,3}+N\lambda_{M,1}+\sum_i\omega_{n_i},
\qquad \omega_n\equiv\langle h|L_nM_{-n}|h\rangle=2nh_M+\frac{c_M}{12}n(n^2-1),
\label{eq:genL3}\\
I^L_5&:\quad \lambda_{L,5}+\frac34N\lambda_{M,1}^2+\sum_i\omega_{n_i}\Big[\frac32h_M+\frac{c_M}{48}(2n_i^2-3)\Big].
\label{eq:genL5}
\end{align}
The generalised eigenspace of content $\{n_i\}$ has dimension $\prod_n(\mu_n+1)$, where
$\mu_n$ is the multiplicity of the part $n$ in the partition.

These statements follow from a filtration argument. Let $\ell$ be the number of
$L$-type oscillators. A positive mode $M_k$ annihilates
the vacuum and commutes with all $M_{-m}$, so it can act non-trivially only on an
$L_{-m}$, which it converts into $M_{k-m}$: $M_{k>0}$ strictly lowers $\ell$. A positive
mode $L_k$ either acts on an $M_{-m}$, preserving $\ell$ and converting a mode $m$ into
$k-m$, or on an $L_{-m}$, preserving $\ell$ or lowering it by one if $k=m$ produces
$L_0$. Negative modes raise $\ell$ by at most one. Every term of $I^M_{2n-1}$ containing a
positive mode therefore strictly lowers $\ell$, so $I^M_{2n-1}=p(M_0)+(\text{strictly
}\ell\text{-lowering})$ with $p$ the polynomial of zero modes and constants. Since
$M_0=h_M+\mathcal N$ with $\mathcal N$ itself $\ell$-lowering, the only generalised
eigenvalue is $p(h_M)=\lambda_{M,2n-1}$, which proves \eqref{eq:genM}. For the mixed
tower each term contains exactly one $L$ letter. The terms $L_{-n}M_n$ and $M_{-n}L_n$
preserve $\ell$ only when the positive mode hits a single oscillator of index $m\ge n$:
for $m=n$ the oscillator is reproduced with the scalar $\omega_n$ (for an $M$-type
oscillator, $[L_n,M_{-n}]=\omega_n$, for an $L$-type one the $M_{-n}L_n$ term gives
$M_{-n}[L_n,L_{-n}]$, which lowers $\ell$), while for $m>n$ it is split into two
oscillators of indices $m-n$ and $n$, a strict refinement of the partition. Merging
of oscillators, as in $L_{-2}M_2L_{-1}^2|h\rangle\propto L_{-2}|h\rangle$, always lowers
$\ell$. Hence $I^L_{2n-1}$ is triangular with respect to the stated filtration and its
generalised eigenvalues are the diagonal entries, which are sums over oscillators of
the single-oscillator value. The latter is computed on $M_{-n}|h_L,h_M\rangle$: for
$I^L_3$ it is $\omega_n$, and for $I^L_5$ the terms $\tfrac34\no{M_{-n}M_0L_n}$ (with
multiplicity two) and $\tfrac{c_M}{24}(n^2-\tfrac32)M_{-n}L_n$ contribute
$\omega_n[\tfrac32h_M+\tfrac{c_M}{48}(2n^2-3)]$, while $\Delta_0$ and the other quadratic
terms annihilate the state. The dimension count follows from choosing, for each part
$n$ of multiplicity $\mu_n$, how many of the $\mu_n$ oscillators are of $L$-type.

Note
that the generalised eigenvalues of all the charges are polynomial in the
weights. This is in sharp contrast with the Virasoro case where the KdV eigenvalues at
level $N$ are roots of polynomials of degree $p(N)$ and are generically irrational
\cite{Bazhanov:1994ft}: the Carrollian charges do not resolve the level degeneracy by
their eigenvalues, but by their Jordan structure. The Jordan block sizes for $N\le3$,
obtained from the ranks of $(I-\lambda)^k$ at generic weights, are listed in
\cref{tab:jordan}. For the supertranslation tower the block structure coincides with
that of $M_0$ itself.

\begin{table}[t]
\centering
\begin{tabular}{@{}cclll@{}}
\toprule
$N$ & $\dim V^{(N)}$ & content $\{n_i\}$ & $I^L_3,\;I^L_5$ & $I^M_3,\;I^M_5$\\
\midrule
1 & 2 & $\{1\}$ & $[2]$ & $[2]$\\
2 & 5 & $\{1,1\}$ / $\{2\}$ & $[3]$ / $[2]$ & $[3,2]$ (single eigenvalue)\\
3 & 10 & $\{1,1,1\}$ / $\{2,1\}$ / $\{3\}$ & $[4]$ / $[3,1]$ / $[2]$ & $[4,3,2,1]$ (single eigenvalue)\\
\bottomrule
\end{tabular}
\caption{Jordan block sizes of the Carrollian KdV charges on the level-$N$ subspace of
a generic highest-weight module. For the mixed tower each oscillator content carries
its own generalised eigenvalue \eqref{eq:genL3}-\eqref{eq:genL5}. For the
supertranslation tower there is a single generalised eigenvalue per level.}
\label{tab:jordan}
\end{table}

\subsection{KdV-deformed characters}
\label{sec:characters}

Traces are insensitive to the Jordan structure and are determined by the generalised
eigenvalues. Since $\lambda_{L,3}(h_L+N,h_M)=\lambda_{L,3}+N\lambda_{M,1}$, and the
generalised eigenspace of content $\{\mu_n\}$ has dimension $\prod_n(\mu_n+1)$,
\cref{sec:descendants} gives
\begin{equation}
\begin{aligned}
\mathrm{Tr}_{V_{h_L,h_M}}\,q^{I^L_1}e^{-\mu I^L_3}
&=q^{\lambda_{L,1}}e^{-\mu\lambda_{L,3}}\sum_{\{\mu_n\}}\prod_{n\ge1}(\mu_n+1)
\big(q^{n}e^{-\mu(n\lambda_{M,1}+\omega_n)}\big)^{\mu_n}\\
&=q^{\lambda_{L,1}}e^{-\mu\lambda_{L,3}}\prod_{n\ge1}\Big(1-q^{n}e^{-\mu(n\lambda_{M,1}+\omega_n)}\Big)^{-2},
\end{aligned}
\label{eq:character}
\end{equation}
using $\sum_{\mu\ge0}(\mu+1)x^\mu=(1-x)^{-2}$. At $\mu=0$ this is the $\BMS$ character
$q^{h_L-c_L/24}\prod_n(1-q^n)^{-2}$. More generally, with chemical potentials for all
the charges constructed so far,
\begin{equation}
\begin{aligned}
&\mathrm{Tr}\,q^{I^L_1}e^{-\mu_3I^L_3-\mu_5I^L_5-\nu_1I^M_1-\nu_3I^M_3-\nu_5I^M_5}
=q^{\lambda_{L,1}}e^{-\mu_3\lambda_{L,3}-\mu_5\lambda_{L,5}-\sum_k\nu_k\lambda_{M,k}}
\prod_{n\ge1}\big(1-q^{n}e^{-\theta_n}\big)^{-2},\\
&\theta_n=n\Big(\mu_3\lambda_{M,1}+\frac34\mu_5\lambda_{M,1}^2\Big)
+\omega_n\Big(\mu_3+\mu_5\Big[\frac32h_M+\frac{c_M}{48}(2n^2-3)\Big]\Big),
\end{aligned}
\label{eq:character2}
\end{equation}
where the commuting charges have been simultaneously triangularised, so that
generalised eigenvalues add. One can construct a series of characters in principle, and this kind of characters can be regarded as Carrollian modification of the deformed characters, quasi modular forms, in \cite{Dijkgraaf:1996iy} (see  also \cite{Downing:2021mfw,Downing:2024nfb,Ashok:2026cyi}). Two features stand out in our setting. First, the supertranslation
chemical potentials $\nu_k$ do not deform the oscillator sum at all: they only dress the
character by the primary eigenvalues. Second, the deformation by the mixed charges is
an explicit infinite product with the $n$-th oscillator weighted by the ``$M$-norm''
$\omega_n$ of the mode, so that the generalised Gibbs ensemble built on the Carrollian
hierarchy is computable in closed form module by module. In the Virasoro case the
corresponding traces are only known perturbatively in the chemical potentials or at
large $c$ \cite{Dymarsky:2019etq,Dymarsky:2018lhf,Maloney:2018yrz}.

\section{Flows and the classical BMS$_3$ hierarchy}
\label{sec:classical}

\subsection{Quantum KdV flows}

The charges generate commuting flows on the currents through the Heisenberg equations
$\partial_{t}\Phi=i[I,\Phi]$. Using the current algebra \eqref{eq:fieldalg} with
$I^L_3=\int\frac{\dd y}{2\pi}\no{T(y)M(y)}$ and $I^M_3=\frac12\int\frac{\dd y}{2\pi}\no{M(y)^2}$,
and integrating by parts with $\int\dd y\,f(y)\partial_y\delta(y-x)=-f'(x)$, one finds
\begin{align}
\partial_{t^L_3}M&=3\,\partial_\phi\!\,\no{M^2}\,/2-\frac{c_M}{12}\partial_\phi^3M,
&\partial_{t^L_3}T&=3\,\partial_\phi\,\no{TM}-\frac{c_L}{12}\partial_\phi^3M-\frac{c_M}{12}\partial_\phi^3T,
\label{eq:flowL}\\
\partial_{t^M_3}M&=0,
&\partial_{t^M_3}T&=3\,\partial_\phi\,\no{M^2}\,/2-\frac{c_M}{12}\partial_\phi^3M .
\label{eq:flowM}
\end{align}
The two flows commute $[\partial_{t^L_3},\partial_{t^M_3}]=0$ because
$[I^L_3,I^M_3]=0$. The supertranslation current is inert under its own tower and evolves
under the mixed tower by a KdV equation with dispersion coefficient $c_M/12$. The
superrotation current is driven by $M$. Equations \eqref{eq:flowL}-\eqref{eq:flowM} are
the quantum Carrollian KdV system, obtained without any reference to a limit.

\subsection{Classical Hamiltonian structure}

Let $T,M$ now denote classical fields with the Poisson brackets obtained from
\eqref{eq:fieldalg} by $[\,\cdot,\cdot\,]\to i\hbar\{\cdot,\cdot\}$, and set
\begin{equation}
k_L=\frac{c_L}{12},\qquad k_M=\frac{c_M}{12}.
\end{equation}
The Lie-Poisson bracket of $\bms$ is represented by the Hamiltonian operator as
\begin{equation}
\mathcal D_{\rm BMS}=
\begin{pmatrix}
2T\partial+T'-k_L\partial^3 & 2M\partial+M'-k_M\partial^3\\[2pt]
2M\partial+M'-k_M\partial^3 & 0
\end{pmatrix},
\qquad
\begin{pmatrix}\dot T\\ \dot M\end{pmatrix}=\mathcal D_{\rm BMS}
\begin{pmatrix}\delta H/\delta T\\ \delta H/\delta M\end{pmatrix},
\label{eq:Dbms}
\end{equation}
where a prime denotes $\partial_\phi$ and $\langle f\rangle=\int_0^{2\pi}\frac{\dd\phi}{2\pi}f$.
The classical charges are the top-degree parts of \cref{sec:contraction} as
\begin{equation}
I^L_1=\langle T\rangle,\quad I^M_1=\langle M\rangle,\qquad
I^L_3=\langle TM\rangle,\quad I^M_3=\tfrac12\langle M^2\rangle .
\end{equation}
The flow generated by $I^L_3$ through \eqref{eq:Dbms} is
\begin{equation}
\partial_{t^L_3}M=3MM'-k_MM''',\qquad
\partial_{t^L_3}T=3(TM)'-k_LM'''-k_MT''',
\label{eq:clflowL}
\end{equation}
and that generated by $I^M_3$ is $\partial_{t^M_3}T=3MM'-k_MM'''$,
$\partial_{t^M_3}M=0$, the classical limits of \eqref{eq:flowL}-\eqref{eq:flowM}.

\paragraph{Spin-six densities:} The derivative coefficients of the spin-six densities
follow from conservation under \eqref{eq:clflowL}. For
$I^M_5=\langle aM^3+b(M')^2\rangle$, integration by parts gives
\begin{equation}
\frac{\dd I^M_5}{\dd t^L_3}=3\,(b-ak_M)\,\big\langle(M')^3\big\rangle,
\label{eq:dI5M}
\end{equation}
so $b=ak_M$, and with $a=\frac14$,
\begin{equation}
I^M_5=\Big\langle\frac14M^3+\frac{c_M}{48}(M')^2\Big\rangle .
\end{equation}
For the mixed tower take $I^L_5=\langle ATM^2+B(M')^2+CT'M'\rangle$. Conservation under
\eqref{eq:clflowL} gives
\begin{equation}
\frac{\dd I^L_5}{\dd t^L_3}=(3B-Ak_L)\big\langle(M')^3\big\rangle+\Big(\frac92C-3Ak_M\Big)\big\langle T'(M')^2\big\rangle,
\end{equation}
hence $B=\frac{Ak_L}{3}$, $C=\frac{2Ak_M}{3}$, conservation under the $I^M_3$ flow gives
the same value of $C$. With $A=\frac34$,
\begin{equation}
I^L_5=\Big\langle\frac34TM^2+\frac{c_L}{48}(M')^2+\frac{c_M}{24}T'M'\Big\rangle,
\label{eq:IL5classical}
\end{equation}
which is the classical limit of \eqref{eq:IL5}. The quantum correction $\Delta_0$ and the
shift $c_L\to c_L+4$ in \eqref{eq:density6} are $O(\hbar)$ relative to the terms displayed
(restoring $\hbar$, $c_{L,M}\propto\hbar^{-1}$).

\subsection{Relation to earlier work}

The existence of a classical hierarchy with $\bms$ Poisson structure was established in
\cite{Fuentealba:2017omf} where two infinite families of commuting Hamiltonians were
built from generalised Gelfand-Dikii polynomials and related to the boundary dynamics of
locally flat three-dimensional spacetimes. With the identification
\begin{equation}
\mathcal J\leftrightarrow T,\qquad \mathcal P\leftrightarrow M,\qquad
c_{\mathcal J}\leftrightarrow\frac{c_L}{12},\qquad c_{\mathcal P}\leftrightarrow\frac{c_M}{12},
\end{equation}
the first members of their two towers coincide up to $n$-dependent normalisations with
the classical limits of our charges: $H^{(k)}_{\rm KdV}\leftrightarrow I^M_{2k+1}$ and
$\tilde H^{(k)}\leftrightarrow I^L_{2k+1}$ for $k=0,1,2$. The present construction can
thus be viewed as the quantisation of that hierarchy with the normalisation and the
quantum corrections fixed by the contraction of the BLZ family.

\section{Extension to Carrollian \texorpdfstring{$W_N$}{WN}-algebras}
\label{sec:WN}

The construction of \cref{sec:contraction} used nothing about the Virasoro algebra beyond
the existence of a commuting family in each chiral half and a contraction that
preserves normal ordering. It therefore applies to any pair of chiral algebras with
quantum KdV charges whose contraction is known. One of the natural generalization is the $W_{N}$ symmetry algebra\cite{Fateev:1987vh,Fateev:1987zh,Bouwknegt:1992wg}. The Carrollian $W_N$-algebras recently
constructed from free fields in \cite{Fredenhagen:2025aqd} provide
exactly such a setting and the free-field realisation makes every step computable. In
this section we work out the case $N=3$ in full: the parent charges are those of the
quantum Boussinesq hierarchy \cite{Bazhanov:2001xm} and we obtain eight Carrollian
charges of spins $2,3,5,6$, their spectrum and their deformed characters. The results
parallel those for $\BMS$ with two new features: a one-loop term in the spin-six mixed
charge that cannot be removed by any local lower charge, and generalised eigenvalues
that are algebraic rather than polynomial in the weights because the spin-two and
spin-three oscillators of each mode mix. Whereas we focus on the $N=3$ case, most of our discussions are applicable to general $N$ as can be seen from Section \ref{sec:WN-prop}.

\subsection{Free-field realisation and the Carrollian contraction}
\label{sec:WN-setup}

\subsubsection*{Parent $W_3$} 

Following \cite{Fredenhagen:2025aqd}, take three currents
$J_1,J_2,J_3$ with $\sum_iJ_i=0$ and
\begin{equation}
[J_{i,m},J_{j,n}]=m\,\big(\delta_{ij}-\tfrac13\big)\,\delta_{m+n,0},
\end{equation}
and define the quantum Miura transform \cite{Fateev:1987zh} with the products
normal-ordered as
\begin{equation}
(\alpha\partial-J_1)(\alpha\partial-J_2)(\alpha\partial-J_3)=(\alpha\partial)^3-u_2\,(\alpha\partial)-u_3,
\label{eq:miura}
\end{equation}
\begin{equation}
u_2=\tfrac12\sum_iJ_i^2+\alpha(\partial J_2+2\partial J_3),\qquad
u_3=J_1J_2J_3-\alpha J_1\partial J_3-\alpha\,\partial(J_2J_3)+\alpha^2\partial^2J_3 .
\end{equation}
Then $\mathcal T=u_2$ is a Virasoro field with $c=2(1-12\alpha^2)$ and
$\mathcal W=u_3-\frac\alpha2\partial u_2$ is primary of weight three. We keep this Miura normalisation of $\mathcal W$
throughout. With plane modes $\cL_n,\mathcal W_n$ the cylinder currents are, in the
convention of \cref{sec:conventions},
\begin{equation}
\mathcal T(\phi)=\sum_n\cL_ne^{-in\phi}-\frac c{24},\qquad
\mathcal W(\phi)=\sum_n\mathcal W_ne^{-in\phi},
\end{equation}
with the mode normal ordering of \cref{sec:no}. For general $N$ the same construction
with $[J_{i,m},J_{j,n}]=m(\delta_{ij}-\frac1N)\delta_{m+n,0}$ gives $W_N$ with
$c=(N-1)\big(1-N(N+1)\alpha^2\big)$. For $N=2$ this is a single boson with
$[J_{1,m},J_{1,n}]=\frac m2\delta_{m+n,0}$ and $c=1-6\alpha^2$.

\subsubsection*{Carrollian currents} 

The In\"on\"u-Wigner contraction of
\cite{Fredenhagen:2025aqd} in its flipped form takes as second copy the time-reversed
free fields
\begin{equation}
[\bar J_{i,m},\bar J_{j,n}]=-m\,\big(\delta_{ij}-\tfrac13\big)\,\delta_{m+n,0},
\end{equation}
with ordinary normal ordering ($\bar J_{m>0}$ annihilating the vacuum) and Miura
parameter $\bar\alpha$, and defines
\begin{equation}
\mathcal J^\pm_i=\frac{\eps^{\pm1}}{2}\big(J_i\pm\bar J_i\big),\qquad
\alpha^\pm=\frac{\eps^{\pm1}}{2}\big(\alpha\pm\bar\alpha\big).
\label{eq:Jpm}
\end{equation}
One has $[\mathcal J^+,\mathcal J^+]=[\mathcal J^-,\mathcal J^-]=0$ and
$[\mathcal J^-_{i,m},\mathcal J^+_{j,n}]=\frac m2(\delta_{ij}-\frac13)\delta_{m+n,0}$ exactly for every $\eps$. The Carrollian Heisenberg algebra is undeformed at
finite $\eps$ in contrast with $\mathfrak{bms}_\eps$ of \cref{sec:map}. Writing
\begin{equation}
u_k=\eps^{-k}\,U^+_k+\eps^{2-k}\,U^-_k+O(\eps^{4-k}),\qquad
\bar u_k=\eps^{-k}\,U^+_k-\eps^{2-k}\,U^-_k+O(\eps^{4-k})
\label{eq:Uexp}
\end{equation}
defines $U^\pm_k$, and at leading order $U^+_k=u_k[\mathcal J^+,\alpha^+]$ and
$U^-_k=D\,u_k$ where $D$ replaces one letter $\mathcal J^+\to\mathcal J^-$ or
$\alpha^+\to\alpha^-$, summed over positions. The Carrollian currents are given by
\begin{equation}
M=2U^+_2,\qquad T=2U^-_2,\qquad
W^+=U^+_3-\frac{\alpha^+}{2}\partial U^+_2,\qquad
W^-=U^-_3-\frac{\alpha^-}{2}\partial U^+_2-\frac{\alpha^+}{2}\partial U^-_2 ,
\label{eq:Wcurrents}
\end{equation}
with modes $L_n,M_n,W^\pm_n$. The pair $(T,M)$ generates $\bms$ in the form
\eqref{eq:bms} with
\begin{equation}
c_L=4-96\,\alpha^+\alpha^-,\qquad c_M=-48\,(\alpha^+)^2\qquad(N=3),
\label{eq:cW3}
\end{equation}
the values $\tilde c_L=(N-1)(2-4N(N+1)\alpha^+\alpha^-)$,
$\tilde c_M=-2(N-1)N(N+1)(\alpha^+)^2$ of \cite{Fredenhagen:2025aqd} at $N=3$. For $N=2$ they are $c_L=2-24\alpha^+\alpha^-$, $c_M=-12(\alpha^+)^2$.

\paragraph{Relation to \cref{sec:map}:} The time-reversed copy is precisely the
antiholomorphic sector quantised on the Carrollian vacuum. Indeed $\bar J_m=iJ'_m$ with
$J'$ a standard free field, so $\bar{\mathcal T}=-\mathcal T'$ with $\mathcal T'$ a
standard Virasoro field of central charge $\bar c'=2(1+12\bar\alpha^2)$ and
\eqref{eq:Uexp} gives
\begin{equation}
\mathcal T=\tfrac12\Big(T+\frac{M}{\eps^2}\Big),\qquad
\mathcal T'=\tfrac12\Big(T-\frac{M}{\eps^2}\Big),\qquad
c=\tfrac12\Big(c_L+\frac{c_M}{\eps^2}\Big)+O(\eps^2),
\end{equation}
which is \eqref{eq:URinverseP} with $\eps_{\rm there}=\eps^2$. The constant $4$ in
$c_L$ is $c+\bar c'$ at $\alpha=\bar\alpha=0$, the one-loop shift that
\cite{Fredenhagen:2025aqd} attribute to the reversed ordering of the second copy. The
flipped construction therefore preserves normal ordering and the highest-weight
conditions which is what the contraction argument needs. The symmetric
construction of \cite{Fredenhagen:2025aqd}, defined through an averaged ordering of
$\mathcal J^+\mathcal J^-$ pairs and giving the classical values
$c_L=-4(N-1)N(N+1)\alpha^+\alpha^-$ is not a normal-ordering-preserving contraction of
two chiral algebras and the contraction formulae of \cref{sec:WN-prop} do not apply to it
(\cref{sec:WN-scope}).

\subsection{The contraction formulae for \texorpdfstring{$W_N$}{WN}}
\label{sec:WN-prop}

Grade the parent mode algebra by $\deg u_{k,n}=k$ and $\deg\alpha=1$, the free-field
letter count. A parent charge $F_s$ of spin $n=s+1$ is a polynomial in $\alpha$ and in
ordered products of modes of the $u_k$, and decomposes as
\begin{equation}
F_s=\sum_{j\ge0}F^{(n-2j)}_s ,
\label{eq:Wgrading}
\end{equation}
since quantum corrections lower the free-field degree by two and the $\mathbb Z_2$
automorphism $(J,\alpha)\to(-J,-\alpha)$ fixes the parity. For $N=2,3$ we verified
that $F_s$ is polynomial in $\alpha$ in Miura normalisation. The charges of the
time-reversed copy follow from $\bar J=iJ'$, $\bar\alpha=i\alpha'$ and after removing an
overall $i^n$ they read $\bar I_s=\sum_j(-1)^jF^{(n-2j)}_s[\bar u,\bar\alpha]$. With
the expansions \eqref{eq:Uexp}, the Carrollian $W_N$ KdV charges are given by
\begin{align}
I^M_s&\equiv\lim_{\eps\to0}\eps^{\,n}\big(F_s+\bar I_s\big)
=2\,F^{(n)}_s\Big|_{u_k\to U^+_k,\;\alpha\to\alpha^+},
\label{eq:WIM}\\
I^L_s&\equiv\lim_{\eps\to0}\eps^{\,n-2}\big(F_s-\bar I_s\big)
=2\Big(D\,F^{(n)}_s+F^{(n-2)}_s\Big)\Big|_{u_k\to U^+_k,\;\alpha\to\alpha^+},
\label{eq:WIL}
\end{align}
where $D$ replaces one $U^+_k$ by $U^-_k$ or one $\alpha^+$ by $\alpha^-$, in place,
and all $I^M_s$, $I^L_{s'}$ mutually commute.
The argument is the same as in \cref{sec:general}: a monomial of degree $d$ becomes
$\eps^{-d}\prod(X^+\pm\eps^2X^-)$ with the ordering preserved which reproduces the
counting of \cref{sec:general} with $(-1)^n$ replaced by the loop parity $(-1)^j$ and
$\eps$ by $\eps^2$. Since the Carrollian Heisenberg algebra is $\eps$-independent, the
two combinations commute identically in $\eps$ as finite matrices on each level of a
Fock module, and hence so do their leading coefficients, no $\mathfrak{bms}_\eps$
deformation needs to be controlled.

For $N=2$ the grading \eqref{eq:Wgrading} differs from the $(\cL,c)$ grading of
\cref{sec:general}, because $c=1-6\alpha^2$ contains a one-loop constant. The results
agree nevertheless: contracting the BLZ charge \eqref{eq:I5cft} in this scheme gives
exactly $I^L_5-\frac12I^M_3+\frac{c_M}{576}I^M_1-\frac{c_M^2}{72576}$ i.e.
\eqref{eq:IL5eps}, with $c_L=2-24\alpha^+\alpha^-$, $c_M=-12(\alpha^+)^2$. Note that
the factor $2^{1-n}$ of \eqref{eq:IM-general} is absorbed here into $M=2U^+_2$.

\subsection{Parent \texorpdfstring{$W_3$}{W3} charges in mode form}
\label{sec:boussinesq}

The quantum Boussinesq charges have spins $s+1$ with $s\not\equiv0\pmod 3$
\cite{Bazhanov:2001xm}. In the Fock module we imposed $[I_5,\mathcal W_0]=[I_5,I_4]=0$
on a mode ansatz consisting of the cubic term, $9\sum\no{\mathcal W\mathcal W}$ and
arbitrary $f_n\cL_{-n}\cL_n$, $g_n\mathcal W_{-n}\mathcal W_n$. This fixes all $f_n$
and $g_n$ at the levels tested ($n\le5$, several values of $\alpha$) and in
particular $g_n=18$ with no $n$-dependence. The result is
\begin{align}
I_1&=\cL_0-\frac c{24},\qquad I_2=\mathcal W_0,\qquad
I_4=\int\!\frac{\dd\phi}{2\pi}\,\no{\mathcal T\mathcal W}=\sum_n\no{\cL_n\mathcal W_{-n}}-\frac c{24}\mathcal W_0,
\label{eq:I124}\\
I_5&=\int\!\frac{\dd\phi}{2\pi}\Big[\no{\mathcal T^3}+9\no{\mathcal W^2}+\frac{c+14}{32}\no{(\mathcal T')^2}-\no{\mathcal T^2}\Big]
+\frac32\sum_{r\ge1}\cL_{1-2r}\cL_{2r-1}
\label{eq:I5W}\\
&=\sum_{n_1+n_2+n_3=0}\no{\cL_{n_1}\cL_{n_2}\cL_{n_3}}
+9\sum_n\no{\mathcal W_n\mathcal W_{-n}}
+\sum_{n\ge1}\Big[\frac{c+14}{16}n^2-\frac{c+8}{4}\Big]\cL_{-n}\cL_n\nonumber\\
&\qquad+\frac32\sum_{r\ge1}\cL_{1-2r}\cL_{2r-1}
-\frac{c+8}{8}\cL_0^2+\frac{c(c+16)}{192}\cL_0-\frac{c^2(c+24)}{13824},
\nonumber
\end{align}
where in \eqref{eq:I5W} the products are mode-ordered as in \cref{sec:no}, so that the
odd-mode term, which has no local density, is written separately as in
\eqref{eq:IL5}. Two comments are in order. First, the $\no{\mathcal T^2}$ term in the spin-six
density is genuine: $W_3$ has no spin-four charge, so, unlike in the Virasoro case, it
cannot be traded for a lower charge. Second, commutativity with $\mathcal W_0$ and
$I_4$ does not fix the coefficients of $\cL_0$ and of the constant in $I_5$, nor the
coefficient of $\mathcal W_0$ in $I_4$, because $I_1$, $I_2$ and constants commute with
everything where \eqref{eq:I124}-\eqref{eq:I5W} fix them by the displayed densities. With
this, \eqref{eq:I5W} agrees with the mode form given in
\cite{Bazhanov:2001xm}: the cubic sum, the coefficients $\frac{c+14}{16}n^2-2-\frac c4$,
$\frac32$, $18$, $9$ and $-\frac{c+8}{8}$ all coincide, and
$I_5^{\rm BHK}=I_5+\frac{c+30}{192}I_1+\mathrm{const}$, $I_4^{\rm BHK}=I_4-\frac14I_2$.
The comparison is meaningful because the Miura normalisation of $\mathcal W$
coincides with that of \cite{Bazhanov:2001xm}: on the vacuum,
$\langle0|[\mathcal W_3,\mathcal W_{-3}]|0\rangle=\frac{c(22+5c)}{144}$ in both. In $\alpha$-form the $\cL_{-n}\cL_n$
coefficient is $n^2-\frac52+\frac32[n\text{ odd}]+\alpha^2\big(6-\frac32n^2\big)$: the
$\alpha^2$ part is classical (degree six in \eqref{eq:Wgrading}) and the rest is
one-loop (degree four). The odd-mode coefficient $\frac32$ is the same as in the
Virasoro charge. On a primary $(h,w)$, with $t=h-\frac c{24}$,
\begin{equation}
I_1=t,\qquad I_2=w,\qquad I_4=tw,\qquad I_5=t^3-t^2+9w^2 ,
\end{equation}
and the classical limit of the spin-six density is $\mathcal T^3+9\mathcal W^2+\frac c{32}(\mathcal T')^2$.

\subsection{The Carrollian \texorpdfstring{$W_3$}{W3} charges}
\label{sec:W3charges}

Expand $M(\phi)=\sum M_ne^{-in\phi}-\frac{c_M}{24}$,
$T(\phi)=\sum L_ne^{-in\phi}-\frac{c_L}{24}$ and $W^\pm(\phi)=\sum W^\pm_ne^{-in\phi}$,
with the mode normal ordering of \cref{sec:no}. The rule ``factors with equal index
commute'' of \cref{sec:no} does not extend to all pairs of the $W_3$ currents since
$[L_k,W^\pm_k]=kW^\pm_{2k}$. Such products do not occur in the charges through spin
six and the pair that does, $W^+_0W^-_0$, is unambiguous because
$[W^-_m,W^+_n]$ is antisymmetric in $(m,n)$, as follows from the $\eps^{-4}$ term of
$[u_{3,m},\bar u_{3,n}]=0$, so that $[W^-_0,W^+_0]=0$. With
$P_n=M_{-n}M_n$ as before, \eqref{eq:WIM}-\eqref{eq:WIL} give
\begin{align}
&I^M_1=\int M,\qquad I^L_1=\int T,\qquad I^M_2=2\!\int W^+,\qquad I^L_2=2\!\int W^-,
\label{eq:W12}\\
&I^M_4=\int\no{MW^+},\qquad\qquad I^L_4=\int\big(\no{TW^+}+\no{MW^-}\big),
\label{eq:W4}\\
&I^M_5=\int\Big[\frac14\no{M^3}+18\no{(W^+)^2}+\frac{c_M}{128}\no{(M')^2}\Big],
\label{eq:WM5}\\
&I^L_5=\int\Big[\frac34\no{TM^2}+36\no{W^+W^-}+\frac{c_L+28}{128}\no{(M')^2}
+\frac{c_M}{64}\no{T'M'}-\frac12\no{M^2}\Big]+\frac34\sum_{r\ge1}P_{2r-1},
\label{eq:WL5}
\end{align}
where $\int\equiv\int_0^{2\pi}\frac{\dd\phi}{2\pi}$. The structure parallels
\cref{sec:spin6-contr}:
\begin{itemize}[leftmargin=*]
\item The supertranslation tower is purely classical,as \eqref{eq:WIM}-\eqref{eq:WIL} require, the
spin-five pair \eqref{eq:W4} receives no quantum correction either.
\item The classical part of $I^L_5$, $2DF^{(6)}_5$, is $D$ applied to $I^M_5$ with
$Dc_M=-96\alpha^+\alpha^-=c_L-4$. It is convenient to write it instead with $c_L$ in
place of $c_L-4$ i.e. as the density \eqref{eq:WL5} with $c_L+28\to c_L$ and without
the last two terms, relative to that the quantum correction is
\begin{equation}
\Delta^{W_3}=\sum_{n\ge1}\Big[\frac7{16}n^2-1+\frac34[n\text{ odd}]\Big]P_n
-\frac12\Big(M_0-\frac{c_M}{24}\Big)^2 ,
\label{eq:DeltaW}
\end{equation}
i.e. $c_L\to c_L+28$ in the coefficient of $(M')^2$, a term $-\frac12\int\no{M^2}$,
and the same odd-mode term $\frac34\sum P_{2r-1}$ as in \eqref{eq:Delta0}. Relative to
the true classical part the shift of the $(M')^2$ coefficient is
$\frac{32}{128}=\frac14$, which is $2F^{(4)}_5$ for the one-loop term
$\frac12\no{(\mathcal T')^2}$ of \eqref{eq:I5W} with $\mathcal T\to\frac12M$. 
The
one-loop terms $-\no{\mathcal T^2}$ and $\frac32\sum\cL_{1-2r}\cL_{2r-1}$ give the
other two pieces and the one-loop constant $4$ in $c_L$ accounts for the remaining
$\frac4{128}$ and for the $-\frac14P_n$ hidden in $-\frac{c_L}{16}P_n$ from
$\frac34\int\no{TM^2}$, exactly as in the $N=2$ comparison at the end of \cref{sec:WN-prop}.
\item Without $\Delta^{W_3}$ the classical mixed charge fails to commute with $I^L_2$
and $I^L_4$ (on most of the 59 states of level $\le3$), although it does commute with
the entire supertranslation tower as for $\BMS$.

\item \emph{Intrinsic check:} Adding the most general $\sum_na_nP_n+\beta M_0^2+\gamma M_0+\delta$
to the classical density and demanding commutativity with $I^{M,L}_2$, $I^{M,L}_4$ and
$I^M_5$ fixes every $a_n$, with no free parameter. The result is
$a_n=\frac7{16}n^2-1+\frac34[n\text{ odd}]$ in the convention of \eqref{eq:DeltaW},
identical to the contraction. The zero-mode terms $\beta,\gamma,\delta$ commute with
everything being polynomials in $I^M_1$ and are fixed by locality i.e. by the
requirement that the $n=0$ term of $\sum_nM_nM_{-n}$ carry the same coefficient as the
others. This is
sharper than the $\BMS$ case where a common shift of the $a_n$ remained free because
it was an admixture of $I^M_3$.

\item The term $-\frac12\int\no{M^2}$ is a genuine, irremovable one-loop term: $W_3$ has
no spin-four charge, so no local lower charge can absorb it. It is the Carrollian image
of the $-\no{\mathcal T^2}$ term in \eqref{eq:I5W}. Consequently the distinguished
representative discussed after \eqref{eq:formal-eigen}, whose primary eigenvalue would
be $\frac34m^2t+36w_+w_-$, is not realised by any local charge of the Carrollian
$W_3$-algebra, the formal eigenvalue contraction selects a local representative only
when the required lower charges exist.
\end{itemize}

\subsection{Spectrum and characters}
\label{sec:W3spectrum}

\subsubsection*{Primaries} 

On $|h_L,h_M,w_+,w_-\rangle$ with $m=h_M-\frac{c_M}{24}$ and
$t=h_L-\frac{c_L}{24}$,
\begin{equation}
\begin{aligned}
&\lambda^M_1=m,\quad \lambda^L_1=t,\quad \lambda^M_2=2w_+,\quad \lambda^L_2=2w_-,\quad
\lambda^M_4=m\,w_+,\quad \lambda^L_4=t\,w_++m\,w_-,\\
&\lambda^M_5=\tfrac14m^3+18w_+^2,\qquad \lambda^L_5=\tfrac34m^2t+36w_+w_--\tfrac12m^2 .
\end{aligned}
\label{eq:W3primary}
\end{equation}
These are the classical charges on constant profiles except for the remnant
$-\frac12m^2$ of the parent $-t^2$, which can be removed only by the non-local
admixture $\frac12(I^M_1)^2$.

\subsection*{Supertranslation tower} 

Each $I^M_s$ has the single generalised eigenvalue
$\lambda^M_s$ on the whole module by the argument of \cref{sec:descendants} i.e. every term
with a positive mode of $M$ or $W^+$ strictly lowers the number of $T$- and $W^-$-type
oscillators. The Jordan blocks, computed exactly and identical for all four $I^M_s$,
are listed in \cref{tab:jordanW}.

\begin{table}[t]
\centering
\begin{tabular}{@{}ccl@{}}
\toprule
level & $\dim$ & Jordan blocks of $I^M_s$\\
\midrule
1&4&$[2,2]$\\
2&14&$[3,3,3,2,2,1]$\\
3&40&$[4^4,3^4,2^4,1^4]$\\
\bottomrule
\end{tabular}
\caption{Jordan block sizes of the supertranslation charges of the Carrollian
$W_3$-algebra on the level-$N$ subspace of a generic highest-weight module (character
$\prod_n(1-q^n)^{-4}$). There is a single generalised eigenvalue per charge and level.}
\label{tab:jordanW}
\end{table}

\subsubsection*{Mixed tower: oscillator branches} 

The generators $M$ and $W^+$ commute with
each other. At mode $n$ the single-oscillator ``plus'' space is two-dimensional spanned
by $M_{-n}|h\rangle$ and $W^+_{-n}|h\rangle$, and modulo strictly refined oscillator
content, each $I^L_s$ acts on it as $a_s(n)\mathbbm {1}+b_s(n)Y_n$ with one common matrix
\begin{equation}
\begin{gathered}
Y_n\,M_{-n}|h\rangle=4n\,W^+_{-n}|h\rangle,\qquad
Y_n\,W^+_{-n}|h\rangle=\frac n6\Big(m+\frac{c_M}{96}n^2\Big)M_{-n}|h\rangle,\\
Y_n^2=s_n^2\,\mathbbm {1},\qquad s_n^2=\frac23n^2m+\frac{c_M}{144}n^4 ,
\end{gathered}
\label{eq:Yn}
\end{equation}
and
\begin{equation}
\begin{array}{lll}
I^L_1:& a_1=n,& b_1=0,\\[2pt]
I^L_2:& a_2=0,& b_2=1,\\[2pt]
I^L_4:& a_4=4n\,w_+,& b_4=m+\frac{c_M}{48}n^2,\\[2pt]
I^L_5:& a_5=\frac{15n}{4}\Big(m^2+\frac{n^2}{24}m\,c_M+\frac{n^4}{2880}c_M^2\Big),\quad& b_5=45\,w_+ .
\end{array}
\label{eq:ab}
\end{equation}
Each oscillator therefore carries a mode $n$, a branch $\sigma=\pm$ (the eigenvalue
$\sigma s_n$ of $Y_n$) and a type ($M$-like or $T$-like). On oscillator content
$\{(n_i,\sigma_i)\}$ the generalised eigenvalue of $I^L_s$ is
\begin{equation}
\lambda^L_s+\sum_i\big[a_s(n_i)+\sigma_i\,b_s(n_i)\,s_{n_i}\big],
\label{eq:Wgen}
\end{equation}
with the branches correlated across all the charges and the generalised eigenspace
has dimension $\prod_{(n,\sigma)}(\mu_{n,\sigma}+1)$. At level one each branch forms a
single Jordan block of size two. In contrast with $\BMS$, the generalised eigenvalues
are algebraic rather than polynomial in the weights because spin two and spin three
mix within each mode. For $\BMS$ the analogue of $Y_n$ is one-dimensional and
\eqref{eq:Wgen} reduces to \eqref{eq:genL3}-\eqref{eq:genL5}.

\subsubsection*{KdV-deformed characters} 

Traces see only the generalised eigenvalues and
the two branches of each mode combine into a hyperbolic cosine:
\begin{equation}
\mathrm{Tr}\,q^{I^L_1}e^{-\sum_s\mu_sI^L_s-\sum_s\nu_sI^M_s}
=q^{t}\,e^{-\sum_s(\mu_s\lambda^L_s+\nu_s\lambda^M_s)}
\prod_{n\ge1}\Big[1-2q^ne^{-A_n}\cosh(B_ns_n)+q^{2n}e^{-2A_n}\Big]^{-2},
\label{eq:Wcharacter}
\end{equation}
with $A_n=\sum_s\mu_sa_s(n)$, $B_n=\sum_s\mu_sb_s(n)$, $s\in\{2,4,5\}$. Since
$s_n$ enters only through $\cosh$, the result is analytic in the weights despite the
algebraic eigenvalues. At zero chemical potentials it reduces to the Carrollian $W_3$
character $q^t\prod_n(1-q^n)^{-4}$, and as for $\BMS$ the supertranslation potentials
$\nu_s$ only dress the prefactor.

\subsection{Scope and general \texorpdfstring{$N$}{N}}
\label{sec:WN-scope}

The equations \eqref{eq:WIM}-\eqref{eq:WIL} hold for every $N$ and every spin $s\not\equiv0\pmod N$, given the
parent charge in Miura form which must be polynomial in $\alpha$. We have computed
only $N=3$ explicitly, and only through spin six. The higher quantum Boussinesq
currents obtained in \cite{Ashok:2024ygp} from thermal correlators and the ODE/IM
correspondence provide the input for the next members of the Carrollian $W_3$
towers. One expects the plus space at each mode to be
$(N-1)$-dimensional, giving $N-1$ branches and in the character, a product over the
roots of an $(N-1)\times(N-1)$ characteristic polynomial in place of
$\cosh(B_ns_n)$. The symmetric construction of \cite{Fredenhagen:2025aqd} is not a
normal-ordering-preserving contraction, so \eqref{eq:WIM}-\eqref{eq:WIL} do not apply to it, which
$\BMS$ modules it produces is a question we leave to future. For
$N=2$ its algebra is still $\BMS$ and the charges of \cref{sec:contraction} apply with its $c_L=-24\alpha^+\alpha^-$, for $N\ge3$ the algebra differs from the
flipped one and would need its own intrinsic construction. Finally, the spin-eight
charges $I_7$ have not been computed, the odd-mode coefficients $\frac32$ (parent) and
$\frac34$ (Carrollian) persisting from $\BMS$ to $W_3$ suggest that the structure of the
one-loop corrections is universal and it would be interesting to understand it from
the free-field point of view.

\section{Summary and discussion}
\label{sec:discussion}

To summarize, we have constructed the quantum KdV charges of two-dimensional Carrollian conformal
field theory. The key observation is that the Carrollian contraction of
$\Vir\oplus\Vir$ to $\BMS$ can be performed at the level of operators once the
antiholomorphic sector is quantised on the vacuum that the contraction selects, a
lowest-weight state of $\bar{\mathcal L}$. In the adapted variables \eqref{eq:flip}
normal ordering and the highest-weight conditions are preserved, and the Virasoro KdV
charges can be contracted term by term. The results in
\eqref{eq:IM-general}-\eqref{eq:IL-general} give the Carrollian charges for every
$n$ in terms of the degree decomposition of the Virasoro charge: the supertranslation
tower $I^M_{2n-1}$ is the classical part of $I_{2n-1}$ transcribed to the
supertranslation current, the mixed tower $I^L_{2n-1}$ is its first polarisation plus
the first subleading piece and commutativity of the whole family is inherited from the
Virasoro case. The same combinations evaluated formally on the Virasoro eigenvalue
polynomials select, modulo lower charges, the representative of each mixed charge
whose primary eigenvalues factorise.

The intrinsic construction on the Carrollian cylinder recovers the same charges from
local densities selected by conservation in the null time $[M_0,I]=0$ which excludes
any density with more than one superrotation current. At spin six the supertranslation
charge is given by its classical density but the mixed charge is not: the classical
density fails to commute with $I^L_3$, and the correction
$\Delta_0=\frac{11}{12}\sum_nn^2M_{-n}M_n+\frac34\sum_rM_{1-2r}M_{2r-1}$ that restores
commutativity is exactly the Carrollian image of the $(c+11)/6$ and odd-mode terms of
the Virasoro charge. The two constructions thus confirm each other precisely where the
quantum content lies, and the classical limit reproduces the bi-Hamiltonian $\BMS$
hierarchy of \cite{Fuentealba:2017omf}. We stress that these quantum corrections
cannot be removed by a change of normal ordering, so that a hierarchy obtained by
normal-ordering the classical Hamiltonians would not commute, and that contracting on
the standard CFT vacuum instead produces divergent reordering sums whose
$\zeta$-regularisation reproduces the correct primary eigenvalues only up to
scheme-dependent admixtures, and fails on descendants.

The spectrum on highest-weight modules has no Virasoro analogue. On primaries the
hierarchy is generated by the spin-two eigenvalues,
$\lambda_{M,2n-1}=2^{1-n}\lambda_{M,1}^n$ and
$\lambda_{L,2n-1}=n2^{1-n}\lambda_{L,1}\lambda_{M,1}^{n-1}$. On descendants every charge
is non-diagonalisable, as $M_0$ is, and the level degeneracy is resolved by the Jordan
structure rather than by the eigenvalues. The generalised eigenvalues are polynomial in
the weights which depend on a descendant only through its oscillator content, and are
additive over oscillators, with the single-oscillator value of $I^L_3$ being the norm
$\omega_n=2nh_M+\frac{c_M}{12}n(n^2-1)$ of the mode. The KdV-deformed characters
therefore resum into closed infinite products,
\eqref{eq:character}-\eqref{eq:character2}, in which the supertranslation chemical
potentials only dress the prefactor. The construction extends to the Carrollian
$W_N$-algebras of \cite{Fredenhagen:2025aqd}, for $N=3$ we obtained the eight charges of
spins $2,3,5,6$ from the quantum Boussinesq hierarchy and found two new features: a
one-loop term $-\frac12\int M^2$ in the spin-six mixed charge that no local lower
charge can absorb, since $W_3$ has no spin-four charge, and a mixing of the spin-two
and spin-three oscillators of each mode that makes the generalised eigenvalues
algebraic, $\pm s_n$ with $s_n^2=\frac23n^2m+\frac{c_M}{144}n^4$, while the characters
remain closed-form products over $\cosh(B_ns_n)$. The odd-mode coefficient $\frac34$
and the pattern of one-loop corrections are the same for $\BMS$ and $W_3$.

Several interesting directions follow from this work. The most immediate is higher spin where
\eqref{eq:IM-general}-\eqref{eq:IL-general} turn every known Virasoro charge, and the
higher Boussinesq currents of \cite{Ashok:2024ygp} into Carrollian charges. The open
question is whether the mixed-tower corrections can always be organised as a shift of
$c_L$ in the derivative terms together with an ordering conversion as at spin six. The
second direction is the generalised Gibbs ensemble of flat holography. As the Carrollian analog of the discussions in \cite{Dijkgraaf:1996iy,Downing:2021mfw,Downing:2024nfb,Ashok:2026cyi}, the deformed characters
are its building blocks, and their behavior under the $\BMS$ modular transformation
\cite{Bagchi:2013lma,Barnich:2012rz} would give the density of states with KdV chemical
potentials. On the gravitational side, the deformed characters also provide the entropy of flat-space cosmologies
carrying KdV charges, the Carrollian analogue of the KdV-charged black holes and
boundary conditions in \cite{Perez:2016vqo,Ojeda:2019xih,Grumiller:2019tyl,Dymarsky:2020tjh}. More technically, the near-horizon constructions of \cite{Ojeda:2019xih,Grumiller:2019tyl} realise the hierarchy on $\hat{\mathfrak u}(1)$ currents, and whether a Carrollian limit relates
them to the $\bms$ hierarchy is worth understanding. 

The remaining directions concern representations and realisations. In induced
representations \cite{Barnich:2014kra,Campoleoni:2016vsh}, where the supertranslations
act by a character on the rest-frame vector, the supertranslation charges act on that
vector by the classical charges evaluated on the supermomentum and the content lies in
the mixed tower. Since
the zero-momentum induced vacuum in a CCFT is a boundary state of the parent CFT
\eqref{eq:ishibashi} when $c_{M}=0$, the charges on that module are related to the action of the
Virasoro KdV charges on conformal boundary states. Hence, comparing the two classes of
representations, CCFT and BCFT, would clarify which is relevant for flat holography. 
Note that there also exist an interesting Carrollian analog of BCFT \cite{Bagchi:2024qsb}, but their focus differs from those of the present work. The free-field
realisation of \cref{sec:WN} gives the hierarchy in a Carrollian free scalar where the
Carrollian analogues of the thermodynamic Bethe ansatz and of the ODE/IM correspondence
\cite{Bazhanov:1996dr,Dorey:1998pt} could be studied along the lines of
\cite{Downing:2021mfw}. For general $N$ one expects $N-1$ oscillator branches per
mode, and the symmetric construction of \cite{Fredenhagen:2025aqd} would need an
intrinsic treatment of its own. We also note that the lattice or microscopic model realization of the quantum KdV charges and integral deformations have not been studied widely\cite{Luscher:1976pb,Grabowski:1994ae,Abanov:2005nt,Nardin:2022mto,Arildsen:2023pru,2026arXiv260720629X}, whereas the profound mathematical structures are well-known (see \cite{1997alg.geom.12009B,2022arXiv220203213V}, for example). Related to this point, when focusing on the lattice realization on the Carrollian systems\cite{Ara:2024fbr,Biswas:2025skv,Banerjee:2026kav}, the role of superrotation has not been studied sufficiently and our construction of the corresponding charges will be fundamental both analytically and phenomenologically. Finally, since $\BMS$ is the residual gauge symmetry
on the tensionless string worldsheet \cite{Isberg:1993av,Bagchi:2015nca}, the
Carrollian KdV charges furnish an infinite set of commuting worldsheet charges whose
role in the tensionless spectrum remains to be understood. We leave these interesting issues to future investigation.

\section*{Acknowledgements}
The authors thank Peng-Xiang Hao and Shunta Takahashi for their participation in the project at the earlier stage. Y.F. thanks Hosho Katsura for many helpful discussions on the quantum KdV charge and Carrollian CFT. 
H.P. was supported by the National Research Foundation of Korea (NRF) grant funded by the Korean government (MSIT) (RS-2022-NR069038). H.P. was supported by Brain Pool program funded by the Ministry of Science and ICT through the National Research Foundation of Korea (RS-2025-25457100).

\textit{AI usage statement:}
The authors used Claude to assist with the analytical computations for KdV charges, $W_{N}$ symmetric models and to improve the clarity of the manuscript. All interpretations, conclusions were conducted and verified by the authors who take full responsibility for the content of this work.

\begin{appendices}

\section{Virasoro KdV charges and their degree decomposition}
\label{app:BLZ}

In the normalisation of \cite{Bazhanov:1994ft}, with $T(u)=-\frac c{24}+\sum_n\cL_{-n}e^{inu}$
on a cylinder of circumference $2\pi$ and the mode normal ordering of \cref{sec:no},
\begin{align}
I_1&=\cL_0-\frac c{24},\\
I_3&=2\sum_{n\ge1}\cL_{-n}\cL_n+\cL_0^2-\frac{c+2}{12}\cL_0+\frac{c(5c+22)}{2880},\\
I_5&=\sum_{n_1+n_2+n_3=0}\no{\cL_{n_1}\cL_{n_2}\cL_{n_3}}
+\sum_{n\ge1}\Big(\frac{c+11}{6}n^2-1-\frac c4\Big)\cL_{-n}\cL_n
+\frac32\sum_{r\ge1}\cL_{1-2r}\cL_{2r-1}\nonumber\\
&\quad-\frac{c+4}{8}\cL_0^2+\frac{(c+2)(3c+20)}{576}\cL_0-\frac{c(3c+14)(7c+68)}{290304}.
\label{eq:I5cft}
\end{align}
Assigning degree one to $\cL_k$ and $c$, the homogeneous pieces are given by
\begin{equation}
I^{(2)}_3=2\sum_{n\ge1}\cL_{-n}\cL_n+\cL_0^2-\frac c{12}\cL_0+\frac{c^2}{576},\qquad
I^{(1)}_3=-\frac{\cL_0}{6}+\frac{11c}{1440},
\end{equation}
\begin{equation}
\begin{aligned}
I^{(3)}_5&=\sum_{n_1+n_2+n_3=0}\no{\cL_{n_1}\cL_{n_2}\cL_{n_3}}
+\frac c6\sum_{n\ge1}\Big(n^2-\frac32\Big)\cL_{-n}\cL_n-\frac c8\cL_0^2+\frac{c^2}{192}\cL_0-\frac{c^3}{13824},\\
I^{(2)}_5&=\sum_{n\ge1}\Big(\frac{11}{6}n^2-1\Big)\cL_{-n}\cL_n+\frac32\sum_{r\ge1}\cL_{1-2r}\cL_{2r-1}
-\frac12\cL_0^2+\frac{13c}{288}\cL_0-\frac{151c^2}{145152},\\
I^{(1)}_5&=\frac{5}{72}\cL_0-\frac{119c}{36288}.
\end{aligned}
\label{eq:I5deg}
\end{equation}
The eigenvalues on a primary of weight $h$ are
\begin{equation}
I_3(h)=h^2-\frac{c+2}{12}h+\frac{c(5c+22)}{2880},\quad
I_5(h)=h^3-\frac{c+4}{8}h^2+\frac{(c+2)(3c+20)}{576}h-\frac{c(3c+14)(7c+68)}{290304},
\end{equation}
whose top-degree parts are $(h-\frac c{24})^2$ and $(h-\frac c{24})^3$ respectively, as
used in \eqref{eq:general-eigen}.

\end{appendices}

\bibliographystyle{JHEP}

\bibliography{ref-KdV}  

\end{document}